\documentclass[%
reprint,
 amsmath,amssymb,
 aps,
]{revtex4-2}
\usepackage{graphicx}
\usepackage{amsmath}
\usepackage{amssymb}
\usepackage{mathrsfs}
\usepackage[T1]{fontenc}
\usepackage{calligra}
\usepackage{array}
\usepackage{xcolor}
\usepackage{float}
\usepackage{soul}
\usepackage{bm}
\usepackage[toc,page]{appendix}
\usepackage{braket}
\usepackage{wrapfig}
\usepackage[colorlinks=true, linkcolor=blue, urlcolor=blue,citecolor=blue]{hyperref}

\usepackage{placeins}

\usepackage{printlen}
\uselengthunit{cm} 

\hypersetup{colorlinks,linkcolor=blue,citecolor=blue,urlcolor=blue}

\begin{document}
    \title{Highly Controllable Spin Qubits in Proximitized Bilayer Graphene Quantum Dots}
    
    \author{Ivan Verstraeten}
    \thanks{These authors contributed equally to this work.}
    \affiliation{Department of Physics, University of Antwerp, Groenenborgerlaan 171, B-2020 Antwerpen, Belgium}
    \author{David T. S. Perkins}
    \thanks{These authors contributed equally to this work.}
    \affiliation{Department of Physics and Centre for the Science of Materials, Loughborough University, Loughborough LE11 3TU, United Kingdom}
    \affiliation{School of Physics, Engineering and Technology and York Centre for Quantum Technologies, University of York, YO10 5DD, York, United Kingdom}
    \author{Bert Jorissen}
    \affiliation{Department of Physics, University of Antwerp, Groenenborgerlaan 171, B-2020 Antwerpen, Belgium}
    \author{Lucian Covaci}
    \affiliation{Department of Physics, University of Antwerp, Groenenborgerlaan 171, B-2020 Antwerpen, Belgium}
    \author{Aires Ferreira}
    \email{aires.ferreira@york.ac.uk}
    \affiliation{School of Physics, Engineering and Technology and York Centre for Quantum Technologies, University of York, YO10 5DD, York, United Kingdom}
	

    
    \begin{abstract}
        Bilayer graphene (BLG) quantum dots (QDs) are emerging as promising candidates for quantum devices for sensing and computing applications. Chiefly, the prospects of BLG QDs for qubits have been bolstered by spectacular recent progress, including, among others, the  demonstrations of long spin relaxation times, single-shot spin readout and spin blockade.  However, for BLG-based QDs to reach their full potential as   platforms to operate qubits, proximity effects from other van der Waals materials will need to be explored. Here, we theoretically show that the single-particle spectrum of BLG QDs proximitized by atomically thin semiconductors features \textit{spin-orbit anticrossings} between states of opposite spin (i.e. a `spin clock transition') at accessible energies, which can be exploited as a robust long-lived qubit. This novel spin qubit is highly tunable by perpendicular electric fields and twist-angle control and admits new prospects for coherent electrical manipulation. Specifically, the application of an inter-layer voltage pulse is shown to drive fast Rabi oscillations on the spin-qubit. 

    \end{abstract}
    
    \maketitle
    
    
    Semiconductor QDs have attracted immense interest both for fundamental studies of correlations and  transport in confined electron systems and from the point of view of applications in quantum computing, particularly as contenders for the realization of spin qubits \cite{Burkard_review_23}. One route to achieving spin-based quantum computing in QDs lies in using carbon-based materials, benefiting from their intrinsically low nuclear spin noise and compatibility with existing semiconductor technology \cite{Hanson2007,Mizuochi2009,Fischer_2009}. Early on, a great deal of effort has gone into carbon nanotubes  as they offer  several attractive features such as  natural spatial confinement and emergent valley degree of freedom \cite{Namada_1992,Saito_1992,Bockrath1997,Tans1997}. Carbon nanotubes   have been  shown to host electrically addressable valley-spin qubits with coherence on the order of tens of nanoseconds \cite{Laird_2013,Pei2017} or even microseconds when integrated with photon cavities in a circuit quantum electrodynamics architecture \cite{Cubaynes2019,Neukelmance2025}. 
    
    More recently, BLG has emerged as another prominent candidate for storing and controlling quantum states, as  underlined by demonstrations of highly tunable QDs with electronic quality on par with gate-defined  QDs based in   mature material platforms like silicon   \cite{Eich2018,Kurzmann2019a,Kurzmann2019b,Banszerus2020}. Important achievements in this field include the detection of long spin relaxation times exceeding 0.2 ms \cite{Banszerus2022}, demonstrations of single-shot spin readout \cite{Gachter2022} and coherent charge oscillations \cite{Hecker2023}, and high-precision measurement of the small intrinsic spin-orbit coupling (SOC) of BLG \cite{Duprez2024}, among others \cite{Tong_2022,Banszerus2023,Garreis2024, Adam2025}. These advances lay the foundations to realize   single-qubit operations in BLG QDs, with coherent quantum manipulation (e.g. achieved via electron spin resonance \cite{Petta_2005,Koppens_2006}) remaining as the main challenge to be overcome. Moreover, on another front, the possibility to operate proximity-coupled BLG devices in the few-carrier regime   has been demonstrated by two research groups last year \cite{Gerber_2025,Dulisch_2025}. These important developments evidence that BLG QDs are ripe for exploration, both experimentally and theoretically. 

    \begin{figure*}
        \centering
        \includegraphics[width=\linewidth]{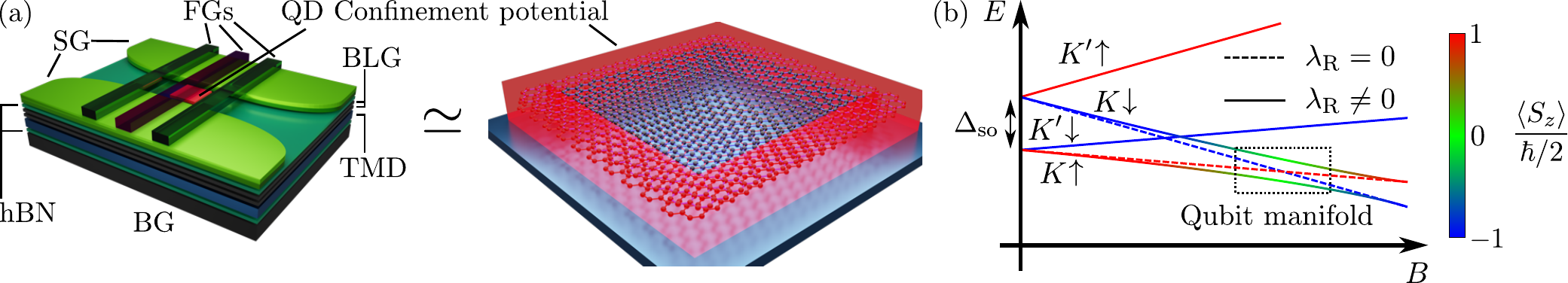}
        \caption{(a): Proposed experimental setup of a proximitized BLG QD, where confinement (red square) is achieved through a combination of a split gate (SG) and finger gates (FGs). 
         The TMD-BLG van der Waals (vdW) heterostructure is encapsulated by hBN and placed on top of a graphite back gate (BG). The system is modeled as a proximitized BLG subject to a hard-wall confinement potential with either circular or square (low-symmetry) geometry. (b): Impact of Rashba SOC ($\lambda_{\text{R}}$) upon the low-lying energy levels as a function of the magnetic field, where solid lines correspond to $\lambda_{\text{R}} \neq 0$ and dashed lines to $\lambda_{\text{R}} = 0$. Rashba SOC gives rise to avoided crossings between spin-valley-split Kramers states with opposite spin, allowing for the creation of a stable qubit manifold that can be controlled electrically via conventional EDSR or a pulsed interlayer voltage.}
        \label{fig:01}
    \end{figure*}
    
    An open question is whether spin proximity effects can be leveraged for creating fast, all-electrical qubits in BLG QDs akin to spin-orbit qubits in silicon and germanium. In this Letter, we answer this question in the affirmative, by proposing a novel scheme to achieve coherent electrical control of a single-particle spin qubit (SPSQ) that relies on two unique BLG features: its layer degree of freedom and the sensitivity of its electronic structure to interface-induced SOC. Aided by accurate real-space electronic structure calculations based on an 8-band tight-binding model, we show that the wide tunability of proximitized BLG lends itself to new possibilities for quantum information processing. A particularly promising route consists of the encoding of single-electron or single-hole qubits into avoided two-level crossings due to proximity-induced SOC (see Fig. \ref{fig:01} (b)), hitherto unexplored.
    
    The low-lying states forming the envisaged SPSQ are located at accessible magnetic field strengths and offer several useful features. First, the avoided crossing region arises from an ubiquitous Rashba-SOC mechanism. These Rashba-split levels are gate tunable and are well separated from higher excited single-particle states. Second, the predicted energy gap at the avoided crossing places the qubit Rabi frequencies in the 0.1--1 GHz range, comparable to the fastest spin-orbit qubits reported so far  \cite{Berg_2013, Voisin_2016, Watzinger_2018, Froning_2021, Wang_2022}. Furthermore, at the avoided crossing, the energy gap, and hence the associated qubit frequency, is insensitive to small changes in the field, $df/dB=0$, thus providing a stable working point for qubit operation. Such a `sweet spot' (also dubbed a clock transition) --- previously exploited in superconducting   \cite{Vion_2002}, molecular \cite{Shiddiq_2016,Collett_2020,Bayliss_22},  and silicon \cite{Wolfowicz_13} systems --- endows the BLG qubit with intrinsic protection against decoherence from magnetic noise. Finally,  the coherent electrical manipulation of the `clock qubit' can be achieved via the commonly used electric-dipole spin resonance (EDSR) as well as a novel method based on the application of interlayer voltage pulses, which may be advantageous for practical implementations.  
    
    \textit{Model.---}We use a real-space tight-binding framework to describe the single-particle physics of a proximitized BLG QD  \cite{long_paper}. The key observation is that low-energy carriers reside in the $\pi$ bands of BLG modified by proximity effects from the host vdW materials \cite{Gmitra17,Island19,Sierra21,Perkins2024_review}. The bare BLG Hamiltonian is modified by two  effects: (i) a spin-orbit interaction resulting from hybridization with the $d$-orbitals of the transition metals, and (ii) a moiré potential from the hBN encapsulation. These effects lead to conspicuous sublattice-resolved potential and hopping terms in the QD Hamiltonian which are sensitive to the TMD-BLG relative rotation angle (twist angle). 
    
    SOC is the main ingredient to address the possibility to induce avoided crossings between spin-up and spin-down QD states. Theory and experiment have uncovered the presence of  a sizable proximity-induced Rashba SOC in both graphene and BLG for typical TMD choices (e.g. WSe$_2$) and for any twist angle, $\theta$ \cite{Yang_2019,Alessandro_19,Naimer_21,Fulop_2021,Rockinger_26}, reaching 15 meV in ultra-clean samples \cite{Wang_19}. Moreover, a spin-valley coupling (also known as Ising SOC \cite{Masseroni_24}), $\lambda_{\text{sv}}=(\lambda_A-\lambda_B)/2$, is generally allowed due to broken sublattice symmetry. Here,  $\lambda_{A(B)}$  denotes the intrinsic-like SOC on the $A$($B$) sublattice. From symmetry, $\lambda_{\text{sv}}(\theta)$ has antiperiodicity upon a $60^\circ$ twist and is guaranteed to vanish  for   $\theta=30^\circ$  \cite{Yang_2019,Alessandro_19,Perkins2024b}. This is in contrast with Rashba SOC, $\lambda_{\text{R}}(\theta)$, which is periodic upon a $60^\circ$ twist and generally non-zero due to the absence of $z\rightarrow-z$ mirror reflection symmetry. Depending on sample quality, the average SOC, $\lambda_{\text{so}}=\sqrt{\lambda_{\text{R}}^2+
    \lambda_{\text{sv}}^2}$, lies in an energy range typically between 1 meV and 10 meV. This significant proximity-induced SOC (greatly exceeding graphene's intrinsic SOC, $\lambda_{\text{int}}\approx 40 \, \mu$eV  \cite{Sichau_19}) has been ascertained from quantum Hall effect measurements \cite{Wang_19}, quasiparticle interference imaging \cite{Sun2023}, and ballistic transport spectroscopy \cite{Rao2023}. Besides SOC, a prominent moiré effect occurs for  crystallographically aligned BLG-hBN interfaces and primarily manifests as a sublattice-staggered potential (mass) in the effective graphene Hamiltonian  \cite{Giovannetti_2007,Ortix12,Wallbank13,Jung_2015,Zollner_2019,Klein_2026}.
    
    Armed with this understanding, we write the full QD Hamiltonian as $H_{\text{QD}} = H_{\textrm{BLG}} + H_{\textrm{SOC}} + H_{\text{EM}} + V_{\text{C}}$, consisting of the bare BLG Hamiltonian, a proximity-induced SOC term, the interaction Hamiltonian due to externally applied  fields, and the confinement potential, respectively. The exact form of these terms is detailed in the Supplementary Material (SM) \cite{SMref}. For simplicity, we assume that the BLG-hBN interface is incommensurate and thus neglect moiré effects. This notwithstanding, our SPSQ is robust to perturbations induced by hBN encapsulation \cite{SMref}.
  
    To make concrete predictions, we follow Ref. \cite{Banszerus2020} and focus on QDs formed by rectangular-shaped confinement potentials  with a barrier height of $\Delta_{0}$, since this choice provides a better quantitative description of experimental results. However, we note that the details of the spatial profile of $V_\text{C}$ are not too important for our proposal. The exception to the rule are QDs with sharp edges, for which the use of more realistic confinement geometries facilitates the emergence of  avoided crossings well isolated from other states \cite{SMref}. Besides $V_\text{C}$ (and a perpendicular electric field to induce a gap), a  time-dependent interlayer potential will also be considered later on, as means to control the SPSQ. A   possible experimental setup is depicted in Fig \ref{fig:01}(a).

    \textit{Spin anticrossings}.---We now highlight the critical features underpinning the emergence of an SPSQ. SOC breaks the four-fold degeneracy of the energy levels into two Kramers pairs (separated by a gap of $\Delta_{\text{so}}$), whose spin degeneracy is then lifted by an out-of-plane magnetic field, $B$, yielding four non-degenerate states, as illustrated in Fig. \ref{fig:01}(b) -- the role of Rashba SOC is negligible for small $B$. Aided by the giant valley $g$-factors (order 10) of BLG \cite{Knothe_18,Lee_20}, these Kramers pairs experience strong orbital splitting (discussed in more detail in the accompanying paper \cite{long_paper}). Concurrently, the  Zeeman splitting plays a central role in slightly increasing (up-spin) or reducing (down-spin) the magnetic evolution gradient of the energy levels. This results in a \textit{would-be} intersection between two states belonging to different Kramers pairs at some field $B^{*}$. Near $B^{*}$, the role of Rashba SOC becomes clear: the crossing is replaced with a spin anticrossing [see Fig. \ref{fig:01}(b)]. 
    
    As discussed later, a long-lived SPSQ  can be realized in the vicinity of $B^{*}$. For $B^{*}$ to be easily accessible, $\Delta_{\text{so}}$ must be sufficiently small to avoid large Kramers pair separations. A simple estimate gives $B^*=\Delta_{\text{so}}/(g_s\mu_B)$, where $g_s=2$ is the spin $g$-factor. Note that the zero-field Kramers pairs' gap is primarily set by $\lambda_{\text{sv}}$ (when it dominates the Kane-Mele-type SOC, $\lambda_{\text{sv}} \gg \lambda_{\text{int}}$) and the degree of wavefunction localization in the proximitized layer, $\eta \in [0,1]$, $\Delta_{\text{so}} \approx 2\eta |\lambda_{\text{sv}}|$. This makes BLG QDs promising platforms for spin-based quantum computing precisely because $\Delta_{\text{so}}$ is highly tunable through the use of gate voltages, twist-engineering, and static pressure \cite{Perkins2026arxiv}, thus allowing us to gain control over $B^{*}$. Whether the SPSQ is electron- or hole-like in nature is determined by the sign of $\lambda_{\text{sv}}$ assuming a fixed sign for the confinement potential. When $\Delta_{0} > 0$, then $K$-valley states are energetically favorable and $\lambda_{\text{sv}} < 0$ ($\lambda_{\text{sv}} > 0$) yields an SPSQ in the electron (hole) sector. The opposite is true when $\Delta_{0}$ is reversed \cite{SMref}. We discuss this behavior in the End Matter, where the mechanism behind the SPSQ formation is further explored.
    
     \begin{figure}
        \includegraphics[width=1\columnwidth]{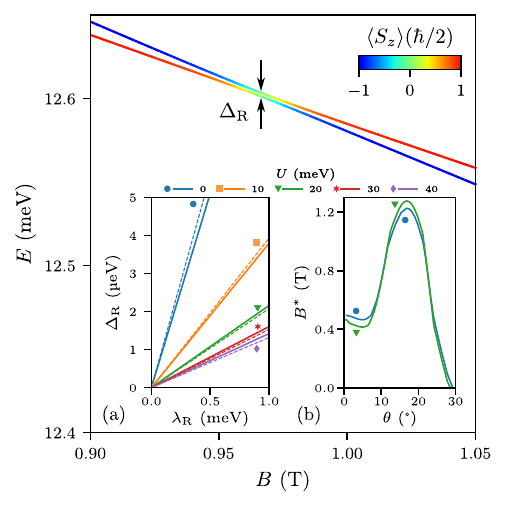}
        \caption{Energy level evolution with $B$ near the  spin anticrossing of a square QD with side length $L = 70$ nm with $\Delta_{0} = 1$ eV, $U = 20$ meV, and $(\lambda_{\text{sv}},\lambda_{\text{R}},\lambda_{\text{int}}) = (-0.1,1.0,0.042)$ meV. Inset (a): avoided spin gap $\Delta_{\text{R}}$ as a function of the proximity-induced Rashba SOC for selected values of $U$. Solid (dashed) lines represent full numerical (perturbative) results. Inset (b): $B^{*}$ as a function of the BLG/TMD twist angle \cite{twist_dependence}. } 
        \label{fig:fig2}
    \end{figure}
    
    \textit{Tunability of the Rashba avoided gap.---}The avoided level crossing can be seen as a first-order perturbative effect  due to the Rashba Hamiltonian connecting up and down spin states from distinct Kramers pairs \cite{SMref}. As such, the Rashba gap at $B^*$, $\Delta_{\text{R}}$, scales linearly with $\lambda_\text{R}$ in the weak SOC limit [see the inset (a) of Fig. \ref{fig:fig2}]. We found this linear behavior holds for $\lambda_{\text{R}} \lesssim 5$ meV, beyond which nonperturbative effects begin to contribute. A zoom-in of a spin anticrossing for a realistic QD size and SOC strength  is shown in Fig. \ref{fig:fig2}: an avoided level crossing with Rashba gap $\Delta_{\text{R}}\simeq 2.36$ $\mu\text{eV}$ is visible here. This effect, corresponding to a qubit operation frequency of 570 MHz, is highly tunable by a \textit{perpendicular electric field}---see inset (a) of Fig. \ref{fig:fig2}. As with $\Delta_{\text{so}}$ (and $B^*$), an externally applied interlayer potential is a knob that can be tuned in-situ to alter the layer localization $\eta$ and hence control the Rashba gap. However, the behavior of $\Delta_{\text{R}}$ with applied interlayer potential $U$ is more subtle than that of $\Delta_{\text{so}}$: upon increasing $U$, the confined electron becomes more localized at non-dimer sites of the proximitized layer. The resulting increase in sublattice polarization effectively quenches $\Delta_{\text{R}}$ as this ultimately derives from intralayer spin-flip hopping processes between nearest-neighbor sites on opposite sublattices. This high sensitivity to $U$ is an important feature of the BLG QD system as it allows experimental setups to tune $\Delta_{\text{R}}$ into desirable regimes, as well as to engender a novel spin manipulation scheme (see later).  
    
    We briefly address the effects of twisting focusing now on $B^*$. A particular $\theta$-parameterization of the proximity-induced SOC (with $0.13\text{ meV}\ge|\lambda_{\text{sv}}(\theta)|>0$ \cite{twist_dependence}) is used for the calculations, but the concept is rather general. The crucial aspect is the aforementioned  properties of $\lambda_{\text{sv}}(\theta)$: it can be made as small as desired to yield accessible $B^*$ and its sign can be inverted by means of 6-fold rotations exchanging the $A$-$B$ sublattices. To demonstrate this, we tracked the evolution of the low-lying states with $\theta$ in the region with $\lambda_{\text{sv}}<0$: the  inset (b) in Fig. \ref{fig:fig2} shows the extracted $B^*(\theta)$. These results show that in principle arbitrarily weak magnetic fields can be used to lock a spin avoided gap. The trade-off is that close to $B=0$ the gap to single-particle higher excited states shrinks significantly, which hampers the qubit coherence.

    \textit{Electrical manipulation via interlayer fields.---}Having established the presence of widely accessible and tunable spin-avoided gaps in the single-particle spectrum, we now discuss the potential of proximitized BLG QDs for efficient manipulation of an SPSQ. The most obvious route is to use EDSR controlled by an alternating electric field \cite{Rashba_1991ElectricDipole,Golovach_2006, Laird_2007,Nowack_2007,Ladriere_2008,Rashba_2008}. To see this, let us denote the states forming the low-energy manifold by $\{|0\rangle,|1\rangle\}$, where $|0\rangle$ and $|1\rangle$ are, respectively, the ground state and first-excited state of a QD biased into the single-electron regime (a similar analysis holds for a single-hole qubit). These states may be precisely locked at the spin-avoided gap, forming  a spin-clock qubit, or slightly detuned from $B^*$. Higher excited states (separated by gaps far exceeding $\Delta_{\text{R}}$; see Fig. \ref{fig:fig2}  and SM \cite{SMref}) play a quantitative, rather than qualitative role, and thus are neglected for simplicity (we address the full dynamics in the End Matter). Let $\mathbf E(t)=\mathbf E_0 \cos(\omega t) $ denote a linearly polarized electric field oriented in the plane of the BLG QD. The EDSR  matrix element  is $z_{\text{so}}=\langle1|\hat{x}|0\rangle$ (we take $\mathbf{E}_{0}$ parallel to the $x$-axis), which  is clearly nonzero due to the opposite-spin admixture of the QD eigenstates near the avoided gap. For the setup in Fig. \ref{fig:fig2} and for a typical electric field strength, $E_0=10^4 \text{ V}/\text{m}$, the  electric-dipole strength, $d_{\text{so}}=eE_{0}|z_{\text{so}}|$, is roughly $0.1 \,\mu \text{eV}$ at  $B=B^*\simeq 0.96 \text{ T}$. This generates usual spin-Rabi oscillations with frequency set by the Rashba gap under resonance conditions i.e. for $\hbar \omega=\Delta_{\text{R}}$.

    \begin{figure}
        \includegraphics[width=0.95 \columnwidth]{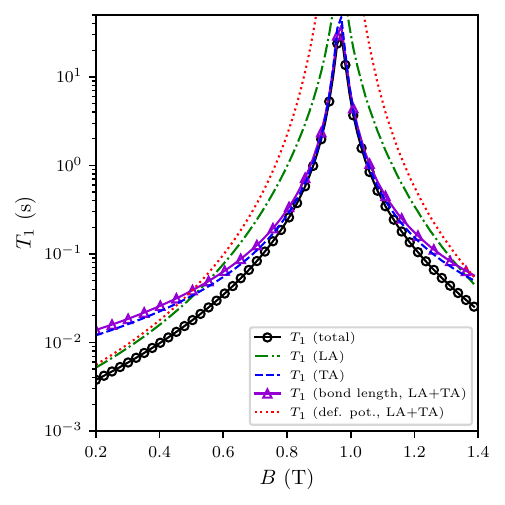}
        \caption{Spin relaxation time $T_1$ ($|1\rangle \rightarrow |0\rangle $) as a function of $B$ for a temperature of 10 mK. At the clock-transition, $B=B^*$, $T_1$ exceeds one second. Away from it, $T_1$ reaches values comparable to non-proximitized BLG QDs  \cite{Gachter2022}. Transverse acoustic phonons (dashed line) provide the main contribution to $T_1$ near $B^*$. For the $T_1$ calculation, we have used standard BLG electron-phonon coupling parameters \cite{Suzuura_2002,Lazzeri_2008,Banszerus_2025,Wang_2025}, namely: a TA (LA) phonon velocity of $1.3$ ($2.4$) $\times10^4$ m/s, a dimensionless bond-length Grüneisen parameter $\beta=2.4$ and a deformation potential of 50 eV \cite{SMref}.  Other parameters as in Fig. \ref{fig:fig2}.}
        \label{fig:fig3}
    \end{figure}
    
    We now focus our attention on a distinct scenario, courtesy of BLG's which-layer degree of freedom. Imagine the application of an AC electric field \textit{perpendicular} to the QD plane. This is achieved by employing a time-dependent gate voltage (see Fig. \ref{fig:01} (a)), which is more practical than standard EDSR. The spin-flip amplitude probability in a system initially prepared in its ground state is now governed by the matrix element $\langle 1 | \Delta  U (t)|0\rangle$, where $\Delta U(t)=U_{\text{ac}}\cos(\omega t)\mathcal L$ is the interaction Hamiltonian and $\mathcal L$  is the real-space layer polarization operator. This quantity is generally nonzero because $\Delta U(t)$ does not commute with the bare Hamiltonian. Thus, Rabi-like oscillations akin to those of the conventional EDSR mechanism are expected to emerge. To see this, it is convenient to model the 2-level system via $H(t)=(\Delta_{\text{R}}/2)\,\sigma_{z}+\cos(\omega t) \,\boldsymbol{\sigma}\cdot  \mathbf{\Phi}$ (in units with $\hbar=1$), where $\boldsymbol{\sigma}$ is the vector of Pauli matrices, $\Phi_{x}+i\Phi_{y}=U_{\text{ac}}\langle1|\mathcal L|0\rangle$ and $\Phi_{z}=U_{\text{ac}}\left[\langle1|\mathcal L|1\rangle-\langle0|\mathcal L|0\rangle\right]$, corresponding to a Landau–Zener–Stückelberg–Majorana Hamiltonian \cite{Shevchenko_2010} with longitudinal ($L$) and transverse ($T$) driving. A standard calculation in the weak-coupling regime yields the spin transition probability $P_{0\rightarrow1}(t)\simeq\frac{\vartheta^{2}}{\Omega^{2}}\,\sin^{2}\left(\frac{\Omega t}{2}\right)$, with $\Omega = \sqrt{\vartheta^{2}+(\omega-\Delta_{\text{R}})^{2}}$, $|\vartheta| = |2 \Phi_{T} J_{1}(\alpha) / \alpha|$, where $\Phi^{2}_{T} =\Phi^{2}_{x} +\Phi^{2}_{y}$, $\alpha = 2\Phi_L/\omega$, $J_{1}$ is the first-order Bessel function of the first kind, and we have assumed $\omega \simeq \Delta_{\text{R}}$. For our reference system (Fig. \ref{fig:fig2}), we find $\mathbf{\Phi}\simeq(-0.16,0.42,-0.56)\,\mu$eV, where we assumed a moderate AC modulation with $U_\text{ac}=5$ meV. Both the $L$ and $T$ couplings are seen to be particularly strong, easily exceeding typical EDSR matrix elements. For a resonant driving, this translates into high-visibility Rabi-like oscillations with a frequency of 105 MHz. 
    
    A  spin-orbital mechanism of EDSR excited by perpendicular-to-plane electric fields was previously proposed by Rashba and Efros \cite{Rashba_2003}. However, in that case the electrical control over the electron's spin exploits the deviation of a quantum well's behavior from the 2D limit. In our novel scheme, the orbital motion is strictly 2D and the time-dependent potential induces spin transitions due to moving the charge towards and away from the proximitized layer. There is no need for tilted magnetic fields \cite{Rashba_2003}. Our proposal can be implemented with state-of-the-art  heterostructures based on high-quality BLG-TMD bilayers \cite{Gerber_2025,Dulisch_2025}. Likewise, one can exploit constant electric pulses, such as a square pulse (DC step), to efficiently drive qubit dynamics around $B^*$. This possibility is discussed in the End Matter, where we show that GHz qubit frequencies are likewise within reach. 

    \textit{Qubit robustness and outlook}.---Having discussed the wide tunability of the low-lying states forming the SPSQ and the various mechanisms of spin-coupling to electric fields, we now address the robustness of the qubit itself. Being based on a clock transition, the qubit has, by construction, intrinsic protection against magnetic noise. The mechanisms that ultimately limit the coherence of the proposed qubit are therefore electrical noise and electron-phonon coupling (EPC). Because the former is device-specific and primarily determined by defect states and remote substrate charges, which are expected to be highly suppressed in ultra-clean hBN-encapsulated devices \cite{Eich2018,Kurzmann2019a,Kurzmann2019b,Banszerus2020,Banszerus2022,Banszerus2022,Gachter2022,Hecker2023,Duprez2024,Tong_2022,Banszerus2023,Garreis2024, Adam2025}, we focus on the intrinsic EPC mechanism. The main question we address here is: How does the energy relaxation time ($T_1$) scale near the avoided level crossing? Because the above encoding schemes are based on devices locked at or nearby $B^*$ (see End Matter), the behavior of $T_1$ at the spin anticrossing, where the effect of Rashba (spin-flip) SOC is the most pronounced, is critical. To answer this question, we computed the $T_1$ time due to acoustic phonon emission processes relaxing the qubit back into the ground state. To arrive at a realistic estimate of $T_1$, we use the full real-space wavefunctions of our reference system (Fig. \ref{fig:fig2}) together with the tight-binding EPC Hamiltonian accounting for hopping modulation and deformation potential contributions (see SM \cite{SMref} for implementation details). The results, obtained at a typical cryogenic base temperature of 10 mK, are summarized in Fig. \ref{fig:fig3}. We see that the relaxation dynamics near $B^*$ are governed by the hopping modulation channel, with transverse acoustic phonons accounting for most of the total electron-phonon scattering rate. The strong enhancement of $T_1$ around $B^*$ suggests that the experimental realization of our spin-clock qubit is highly feasible.
  
    The novel spin-clock qubit proposed here possesses two distinct advantages for the purposes of quantum computing: wide tunability and long spin lifetimes. Exploiting the unique features of BLG QDs, the operation of these qubits can be performed by purely electrical means using both conventional in-plane EDSR and out-of-plane AC voltage pulses, enabling fast single-qubit operations.
    
    \textit{Acknowledgements}.---DTSP and AF acknowledge support from the Royal Society (London) under Grants No. URF\textbackslash R\textbackslash 191021 and No. RF\textbackslash ERE\textbackslash 210281. DTSP further acknowledges support from EPSRC through Grant Nos. EP/X012557/1 and EP/T034351/1. IV and LC acknowledge support from Research Foundation-Flanders (FWO) and from the University of Antwerp Research Fund (BOF). BJ acknowledges the support of the FWO (FWO/11E5821N). The computational resources and services used in this work were provided by University of York High Performance Computing service (Viking) and the VSC (Flemish Supercomputer Center) funded by the FWO. We thank Daniela F. C. Gonçalves for useful comments on an early version of the manuscript. 
    
%



    \begin{figure*}
        \centering
        \includegraphics[width=\linewidth]{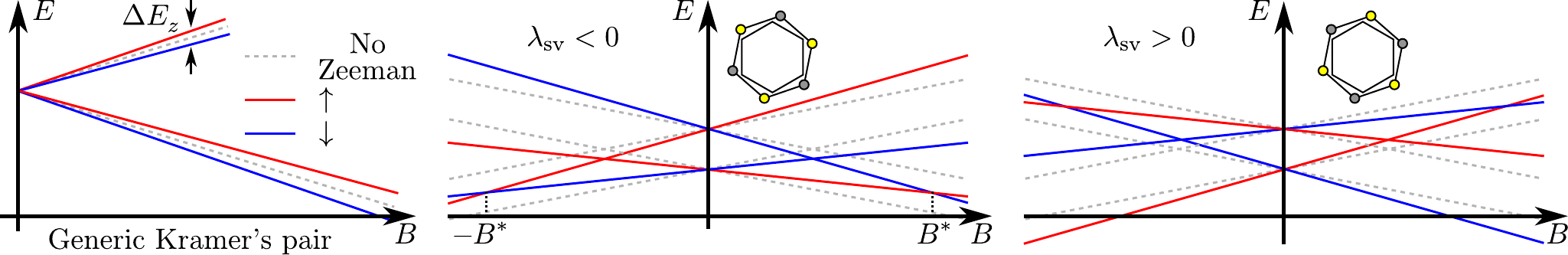}
        \caption{Effect of Zeeman splitting, $\Delta E_{z}$, on a generic Kramers pair in addition to the orbital splitting (left). Depending on the sign choice of $\lambda_{\text{sv}}$ the SPSQ exists at some finite magnetic field, $\pm B^{*}$, in the electron (middle) or hole (right) sector. The inset schematics show how the two scenarios are related by a $60^{\circ}$ rotation of the TMD substrate. Here we consider $\lambda_{\text{R}} = 0$ and a confinement potential biasing the proximity-coupled layer, $\Delta_{0} > 0$.}
        \label{fig:fig_end_matter_1}
    \end{figure*}
    
    \section{End Matter}

    In this End Matter, we present a more detailed explanation of how the spin-valley SOC influences the parameter space hosting the SPSQ, followed by an example of the Rabi dynamics induced by a square-well pulse.

    The emergence of the SPSQ relies on the interplay between valley-orbital and spin Zeeman splittings. At low magnetic fields and without Zeeman coupling, each spin-valley-split Kramers pair at energy $E_0$ splits linearly as $E_{\pm} = E_{0} \pm g_{v} \mu_B B_{z}$ (grey dashed lines in Fig. \ref{fig:fig_end_matter_1}). Because states within the same valley share the same slope, levels from the two Kramers pairs evolve in parallel and never cross. Including the spin Zeeman interaction increases (decreases) the slope of spin-up (-down) states (red and blue lines in Fig. \ref{fig:fig_end_matter_1}). Consequently, opposite-spin states residing in the same valley, one from each Kramers pair, acquire different magnetic gradients and intersect at a finite field $B^{*}$ to form the qubit manifold.
    
    The sign of $\lambda_{\text{sv}}$ determines whether this manifold forms in the single-electron or single-hole sector, as illustrated in Fig.~\ref{fig:fig_end_matter_1} for $\Delta_0 > 0$. With $B_z > 0$, the $\ket{K',\uparrow}$ and $\ket{K',\downarrow}$ states increase in energy, while $\ket{K,\uparrow}$ and $\ket{K,\downarrow}$ decrease. For $\lambda_{\text{sv}} < 0$, the lower Kramers pair $\{\ket{K,\uparrow}, \ket{K',\downarrow}\}$ lies below $\{\ket{K',\uparrow}, \ket{K,\downarrow}\}$ at $B_z = 0$. Increasing $B_z$ causes $\ket{K,\uparrow}$ (from the lower pair) and $\ket{K,\downarrow}$ (from the upper pair) to intersect as the two lowest-energy states, defining a single-electron spin qubit. Conversely, for $\lambda_{\text{sv}} > 0$, the zero-field ordering of the Kramers pairs is inverted. The intersection for $B_z > 0$ then occurs between the two highest-energy states, $\ket{K',\uparrow}$ and $\ket{K',\downarrow}$, which corresponds to a single-hole spin qubit (or a three-electron  state in the electron sector). Experimentally, the sign of $\lambda_{\text{sv}}$, and thus the carrier type of the qubit, can be reversed by rotating the TMD layer by $60^{\circ}$~\cite{Yang_2019,Alessandro_19,Perkins2024b}.

    \begin{figure}
        \includegraphics[]{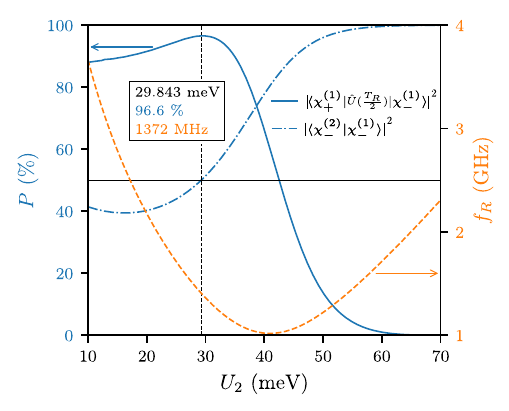}
        \caption{Visibility (solid blue curve), Rabi frequency (dashed orange curve), and projection of the post-pulse ground state onto the pre-pulse ground state (dash-dotted blue curve), for a set of independent pulses with pre-pulse interlayer potential $U_{1} = 70$ meV and post-pulse potential $U_2$. The visibility is the maximal overlap of $|\chi_{+}^{(1)}\rangle$ with time-evolved state $\hat{U}(t) \ket{\chi_{-}^{(1)}}$, where $\hat{U}(t)=e^{-i\hbar H^{(2)}t}$ is the evolution operator defined by the post-pulse Hamiltonian. The maximal overlap occurs at $t=T_\text{R}/2$, where $1/T_{\text{R}} = f_{\text{R}}$ is the Rabi frequency. The maximal visibility reached here is $P_{\text{max}} \simeq 97 \%$, at $U = 29.8$ meV, which algins with $|\langle\chi_{-}^{(2)}|\chi_{-}^{(1)}\rangle|^2 = 0.5$, and yielding a Rabi frequency of $f_{\text{R}} = 1372$ MHz. The QD in this simulation has a square geometry with a side length $L = 70$ nm, a confining mass of $\Delta_{0} = 1$ eV, while the additional parameters are set as $B = 0.96$ T, $\lambda_{\text{R}}^{\null} = 3$ meV and $\lambda_{\text{sv}}^{\null} = -0.1$ meV.}
        \label{fig:fig_end_matter_2}
    \end{figure}
  
    We now turn our attention towards the time-evolution of the SPSQ controleld via electrical manipulation. Fig. \ref{fig:fig_end_matter_2} presents the dynamics (Rabi frequency and amplitude) of a single-electron spin qubit subjected to different square-wave electrical pulses using a numerical tight-binding approach to account for all energy levels. The system is defined by a fixed magnetic field of $B \simeq 0.96$ T, which corresponds to $B^{*}$ when $U \simeq 40$ meV. The SPSQ is initialized in the ground state, $\ket{\chi_{-}^{(1)}}$, defined by an interlayer potential of $U_{1}$ corresponding to a maximally spin-polarized state (i.e. away from the anti-crossing), and the square-wave pulses shift the interlayer potential to some $U_{2}$. We choose this to avoid excessively large Rabi frequencies when $U_{2}$ yields high-visibility Rabi oscillations. For the $U_{2}$ sweep shown in Fig. \ref{fig:fig_end_matter_2}, we consider $U_{2} < U_{1} = 70$ meV. We observe that the Rabi frequency is minimal at $U \simeq 40$ meV, which corresponds to a minimum in $\Delta_{\text{R}}(U)$. However, whilst the maximal transition probability, $P_{\text{max}}$, occurs at $U_{2} \simeq 30$ meV, there is a wide range of pulse amplitudes that yield $P > 0.9$ for $17 \text{ meV} \lesssim U_{2} \lesssim 35 \text{ meV}$ and $P > 0.95$ from $26 \text{ meV} \lesssim U_{2} \lesssim 32 \text{meV}$. This evidences a large resolution for experimental observation of these Rabi oscillations without need for excessive fine-tuning of the qubit control field.
    
    The offset of $P_{\text{max}}$ from the spin anti-crossing is because the initial states, $\ket{\chi_{\pm}^{(1)}}$, at $U_1$ are not perfectly spin polarized, $|\langle S_{z} \rangle_{\pm}| \simeq 0.8 (\hbar/2)$, meaning that the poles of the qubit Bloch sphere are not simply the spin-up and spin-down states, but rather their superpositions. Hence, the maximal transition probability will only occur on the equator of this Bloch sphere where the post-pulse state, $\ket{\chi_{-}^{(2)}}$, is formed of equal superpositions of both pre-pulse states, $|\langle \chi_{\pm}^{(1)}|\chi_{-}^{(2)}\rangle|^{2} = 0.5$. These numerical results validate the use of the effective two-level model presented in the main text, where the inclusion of remote energy levels outside of the qubit manifold only modify the dynamics at a small quantitative level, such as preventing $P_{\text{max}} = 1$ exactly.

    \clearpage


    \begin{widetext}
    
    \section*{Supplemental Material for ``Highly Controllable Spin Qubits in Proximitized Bilayer Graphene Quantum Dots''}

    \FloatBarrier
    
    \setcounter{section}{0}
    \setcounter{equation}{0}
    \setcounter{figure}{0}
    \setcounter{table}{0}
    \setcounter{page}{1}
    
    \renewcommand{\theequation}{S\arabic{equation}}
    \renewcommand{\thesection}{S\arabic{section}}
    \renewcommand{\thesubsection}{S\arabic{section}.\arabic{subsection}}
    \renewcommand{\thesubsubsection}{S\arabic{section}.\arabic{subsection}.\arabic{subsubsection}}
    \renewcommand{\thefigure}{S\arabic{figure}}
    \renewcommand{\thetable}{S\arabic{table}}

    \section{Model}

    The tight-binding Hamiltonian of an electrostatically-defined quantum dot (QD) in proximitized bilayer graphene (BLG) with applied out-of-pane electromagnetic fields is
\begin{equation}
\begin{split}
    H_{\text{QD}} = &-\gamma_{0}^{\null} \sum_{\langle i,j \rangle,l} \left( a_{il}^{\dagger} b_{jl}^{\null} + b_{il}^{\dagger} a_{jl}^{\null} \right) + \gamma_{1}^{\null} \sum_{i} \left( a_{i1}^{\dagger} b_{i2}^{\null} + b_{i2}^{\dagger} a_{i1}^{\null} \right)
    \\
    &- \gamma_{3}^{\null} \sum_{\langle\!\langle i,j \rangle\!\rangle'} \left( a_{i2}^{\dagger} b_{j1}^{\null} + b_{i1}^{\dagger} a_{j2}^{\null} \right) + \gamma_{4}^{\null} \sum_{\langle\!\langle i,j \rangle\!\rangle'} \left( a_{i1}^{\dagger} a_{j2}^{\null} + a_{i2}^{\dagger} a_{j1}^{\null} + b_{i1}^{\dagger} b_{j2}^{\null} + b_{i2}^{\dagger} b_{j1}^{\null} \right) + \Delta_d \left (a^\dagger_{i1}a_{i1}+b^\dagger_{i2}b_{i2} \right )
    \\
    &+ \frac{i}{3\sqrt{3}} \sum_{\langle\!\langle i,j \rangle\!\rangle,l} \nu_{ij}^{\null} \left( \lambda_{A,l}^{\null} \, a_{il}^{\dagger} s_{z}^{\null} a_{il}^{\null} + \lambda_{B,l}^{\null} \, b_{il}^{\dagger} s_{z}^{\null} b_{jl}^{\null} \right) + \frac{2i}{3} \sum_{\langle i,j \rangle,l} \lambda_{\text{R},l}^{\null} \left[ a_{il}^{\dagger} \, (\mathbf{s} \times \mathbf{d}_{ij})_{z}^{\null} \, b_{jl}^{\null} + b_{il}^{\dagger} \, (\mathbf{s} \times \mathbf{d}_{ij})_{z}^{\null} \, a_{jl}^{\null} \right]
    \\
    &+ \frac{U(t)}{2} \sum_{i} \left( a_{i1}^{\dagger} a_{i1}^{\null} + b_{i1}^{\dagger} b_{i1}^{\null} - a_{i2}^{\dagger} a_{i2}^{\null} - b_{i2}^{\dagger} b_{i2}^{\null} \right) + \frac{g_{0}}{2} \mu_{\text{B}}^{\null} B_{z}^{\null}(t) \sum_{i,l} \left( a_{il}^{\dagger} s_{z}^{\null} a_{il}^{\null} + b_{il}^{\dagger} s_{z}^{\null} b_{il}^{\null} \right)
    \\
    &+ \frac{1}{2} \sum_{i,l} \Delta_{i}^{\null} \left(b_{il}^{\dagger} b_{il}^{\null} -a_{il}^{\dagger} a_{il}^{\null}\right),
\end{split} \label{Full_Hamiltonian}
\end{equation}
where $a_{il}^{\dagger} = (a_{il\uparrow}^{\dagger},a_{il\downarrow}^{\dagger})$ 

($b_{il}^{\dagger} = (b_{il\uparrow}^{\dagger},b_{il\downarrow}^{\dagger}))$

are the spinful creation operators for an electron on the $i^{\text{th}}$ site of the $A$ ($B$) sublattice in layer $l=1,2$ and $\mathbf{s}=(s_x,s_y,s_z)^{\text{T}}$ is the vector of Pauli matrices acting on the spin degree of freedom. Each line of the Hamiltonian is grouped according to:
\begin{enumerate}
    \item Nearest-neighbor intralayer (interlayer) hopping, $\gamma_{0}^{\null}$ ($\gamma_{1}$). 

    \item Skew (next-nearest-neighbor interlayer) hopping, $\gamma_{3}^{\null}$ ($\gamma_{4}^{\null}$). The restriction of the sum to next-nearest-neighbours belonging to opposite layers is indicated by $\langle\!\langle i,j \rangle\!\rangle'$. Dimer-site energy offset ($\Delta_d$) is also included \cite{SM_note,Kuzmenko_2009}.

    \item Proximity-induced spin-orbit coupling (SOC), where $\lambda_{\sigma,l}$ is the sublattice resolved SOC in layer $l$, $\lambda_{\text{R},l}^{\null}$ is the Rashba SOC in layer $l$, $\mathbf{d}_{ij}^{\null} = \mathbf{r}_{i}^{\null} - \mathbf{r}_{j}^{\null}$ with $\mathbf{r}_{i}$ is the position of the $i^{\text{th}}$ atom of the relevant sublattice and layer and $\nu_{ij}^{\null} = \pm 1$ distinguishes between clockwise ($+$) and anti-clockwise ($-$) tunnelling around a hexagon centre. 

    \item Interlayer potential, $U$, and Zeeman splitting generated by the application of out-of-plane electric and magnetic fields, respectively, where $g_{0}^{\null} = 2$ is the free electron $g$-factor.

    \item QD confinement potential, $V_C$, modeled as a layer-symmetric staggered potential, as detailed below. The spatial profile of $\Delta_i$  is shown in Fig. \ref{fig:supp_01}.
    
\end{enumerate}
Additionally, the application of an out-of-plane magnetic field modifies all hopping processes in Eq. (\ref{Full_Hamiltonian}) according to the Peierls substitution. That is to say, the tunnelling amplitude, $t_{mn}^{\null}$, describing an electron moving from the atomic site at $\mathbf{r}_{m}^{\null}$ to the atomic site at $\mathbf{r}_{n}$, is replaced according to
\begin{equation}
    t_{mn}^{\null} \rightarrow t_{mn}' = t_{mn}^{\null} \, \text{exp} \left(i \frac{\pi}{\phi_{0}} \int_{\mathbf{r}_{n}}^{\mathbf{r}_{m}} d\mathbf{r} \cdot (\mathbf{B}(t) \times \mathbf{r}) \right).
    \label{eq:Peierls_substitution}
\end{equation}
We allow for time-dependent electromagnetic fields that may be used for qubit control via electron spin resonance (ESR), electric dipole spin resonance (EDSR) or inter-layer pulses.  

For the confinement potential, we choose a layer-symmetric staggered on-site potential as used in Ref. \cite{Banszerus2020} to compare theory directly against Coulomb resonance measurements in a BLG QD. The staggered potential (in the notation of Ref. \cite{long_paper}) is given by
    \begin{equation}\label{eq:Delta_fermidirac}
        \Delta_{i} = \Delta_{0} \left[ \frac{1}{1+e^{(R_{1}-|x_{i}|)/\delta}} + \frac{1}{1+e^{(R_{2}-|y_{i}|)/\delta}} \right],
    \end{equation}
    where $(x_{i},y_{i})$ is the position of the $i^{\text{th}}$ carbon atom, $R_{1,2}$ define the QD side lengths, $\delta$ characterizes the edge smoothness, and $\Delta_{0}$ the barrier height. Specifically, we  consider a soft square QD with $R_{1} = R_{2} = 35$ nm $=L/2$, $\delta = 2.5$ nm and $\Delta_{0} = 1$ eV. These parameters are comparable to the ones used to model the experiment of Ref. \cite{Banszerus2020}. For further insights into the barrier height choice, we refer the reader to the accompanying paper \cite{long_paper}. 

    Because the confining mass term emulates a transverse electric field at low energies, it also creates a layer-bias of the QD states, depending on the charge carrier polarity (see also Ref. \cite{long_paper}). $\Delta_0$ and the interlayer potential $U$ should have the same sign in order to retain a sizable band gap \cite{long_paper}. We use a positive $\Delta_0$ and $U$ such that the positive low energy QD states are around $95\%$ localized in the top (proximitized) layer, as discussed in what follows.

\begin{figure}[H]
    \centering
    \includegraphics[]{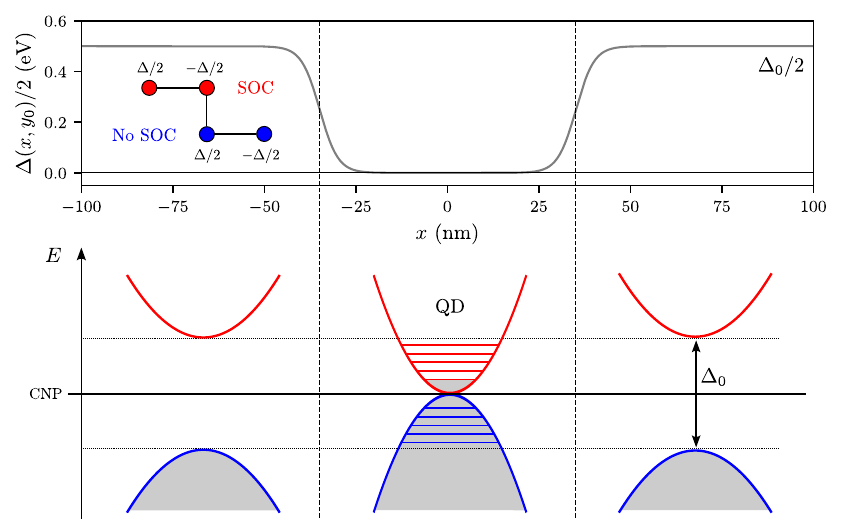}
    \caption{Mass-term spatial profile, $\Delta(x,y)$ (here shown along $y = 0$), used as the confinement potential for a square QD with sides of $70$ nm, depth $\Delta_0 = 1$ eV and edge smoothing of $\delta = 2.5$ nm. The mass term transitions from its maximal absolute value to zero over a length of about $30$ nm. The small inset schematic depicts the four atoms of the BLG unit cell. Shown below is a schematic of the low energy bulk band structure corresponding to the potential above. Outside the QD, the mass term results in a band gap of $\Delta_0$, whereas it diminishes inside the QD, creating localized states with a discrete spectrum (red/blue lines). A Fermi level above the CNP will result in an electron QD, as depicted by the gray filling color. The red and blue colors indicate the layer localization, and thereby whether the levels are strongly affected by the proximity induced SOC. However, the pictured bands do not reflect this effect.}
    \label{fig:supp_01}
\end{figure}

\section{Sensitivity of the QD spectrum to geometry and model parameters}

\subsection{Sign of the confining mass $\Delta_0$ and electric field $U$}
First, we note that $\Delta_0$ and $U$ should have the same sign in order to retain a sizable band gap  \cite{long_paper}. Figure \ref{fig:supp_02} compares the low energy spectrum for $\Delta_0,U>0$ with that for $\Delta_0,U<0$. Since the confining mass emulates a transverse electric field at low energies, inverting the sign of the confining mass $\Delta_0$  flips the layer-localization of the QD energy levels.  The maximum degree of layer localization varies between 90 and 95$\%$ in either layer. Additionally, flipping the sign of $\Delta_0$ and $U$, also inverts the orbital magnetic moment. Consequently, the lowest energy spin anticrossing moves from the electron spectrum to the hole spectrum, as highlighted by the circles in the left and right panels.

\begin{figure}
    \centering
    \includegraphics[width=0.9\linewidth]{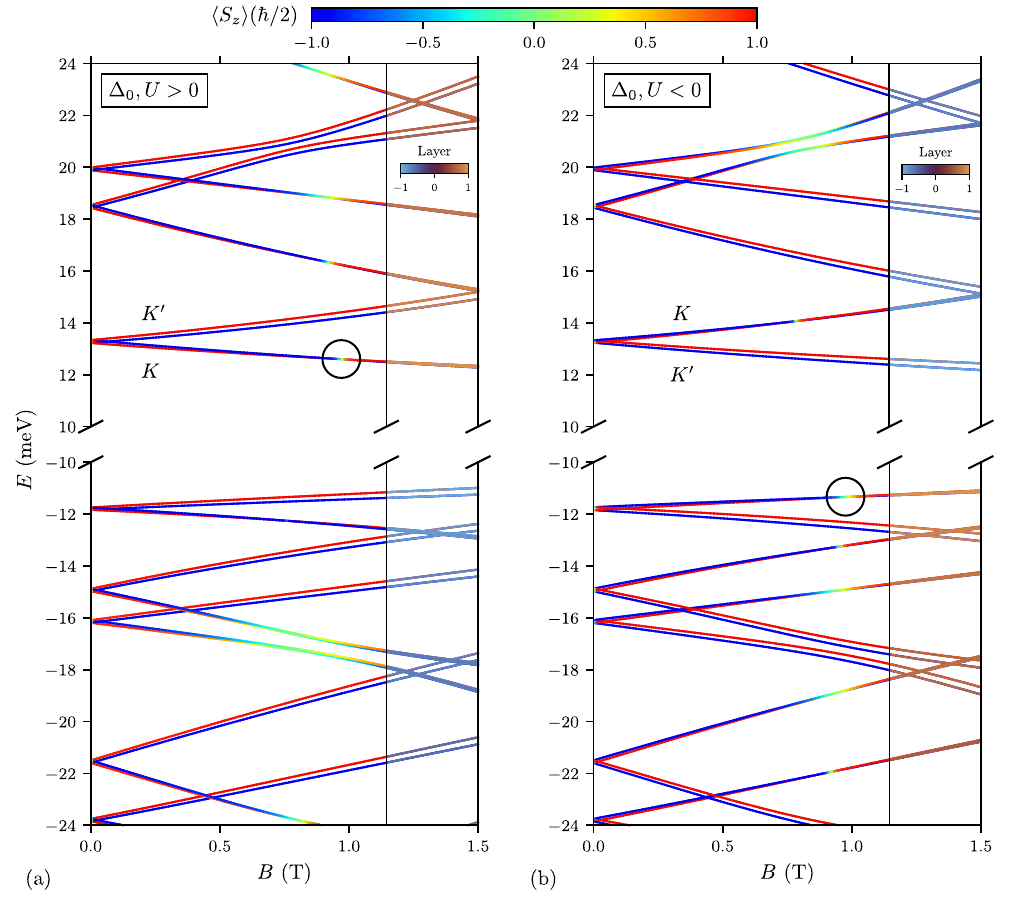}
    \caption{Energy level evolution with  magnetic field for a square QD with side length $L = 70$ nm, created with a confining mass of (a) $|\Delta_{0}| = 1$ eV.  A perpendicular electric field is applied across the system to open a gap ($|U| = 20$ meV). The sign of both $\Delta_0$ and $U$ is positive in (a) and negative in (b). The proximitized (top) BLG layer has a spin-valley coupling of $\lambda_{\text{sv}} = -0.1$ meV and a Rashba SOC of $\lambda_{\text{R}} = 1$ meV. The main color bar represents the spin projection $\langle S_z \rangle$. Both panels contain a window where the layer localization is indicated instead, with $(-)1$ corresponding to the (bottom) top layer. In both figures, a circle highlights the lowest energy spin anticrossing, leading to a small gap of approximately $2.2$ $\mu$eV (a) and $5.5$ $\mu$eV (b).}
    \label{fig:supp_02}
\end{figure}

\subsection{Skew hoppings in square and circular QDs}
The impact of skew hoppings and QD geometry is illustrated in Fig. \ref{fig:supp_03}. The more realistic square geometry results in larger gaps at the spin anticrossings, which we attribute to enhanced spin-orbital mixing upon lowering the symmetry (see also Sec. \ref{sec:selec_rules}). In either geometry, the skew hoppings result in a non-uniform shift of the energy levels on the order of $1$ meV. For the square QD, these also yield larger avoided gaps.

\subsection{Mass term due to adjacent hBN layer}

As discussed in the main text, significant moiré effects are expected for lattice-matched BLG/hBN. While a detailed study of such a scenario is beyond the scope of this work, we consider here the an important effect in commensurate heterostructures, i.e. the emergence of a sublattice-staggered potential (mass) due to the broken inversion symmetry of the hBN crystal. Specifically, we focus on the $G=0$ (uniform) component, which can reach reach values upwards of 20 meV \cite{Jung_2015}. Figure \ref{fig:supp_05} shows that the addition of a large mass term in the bottom layer ($\Delta_{\text{hBN}}=20$ meV) preserves all the essential features of the electronic level structure, including the value of $B^*$ (the field   at the spin anticrossing). The primary effect of the mass term is an inconsequential global energy shift ($+0.2$ meV). Note that the electronic states are strongly localized in the BLG layer adjacent to the TMD, which explains the weak effect.

\subsection{Smoothing}
Figure \ref{fig:supp_04} shows the effect of making the edge of the confining potential smooth instead of sharp. Most noticeably, smoothing moves the energy levels up in energy as the effective dimension of the QD is reduced. No clear correlation was found between the degree of smoothing and the size of the spin anticrossings.

\begin{figure}[!b]
    \centering
    \includegraphics[width=0.9\linewidth]{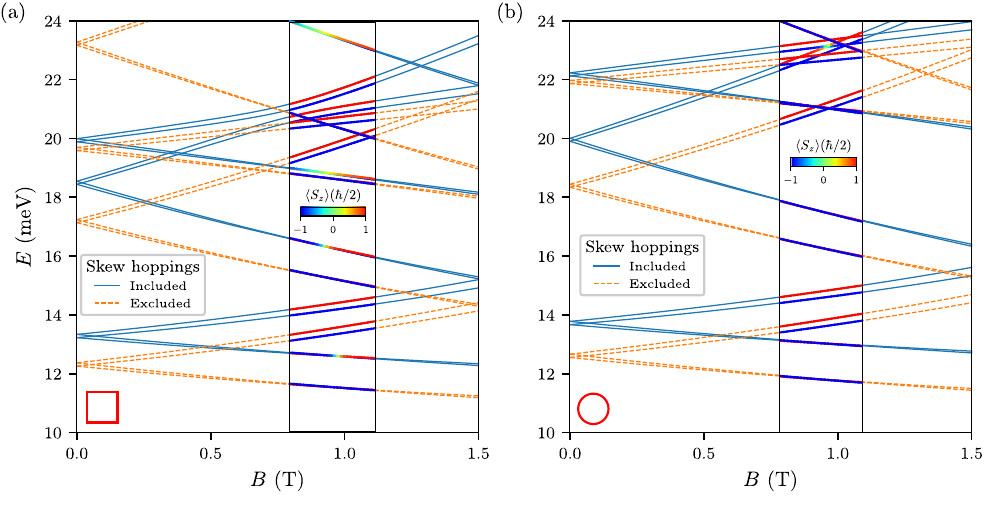}
    \caption{Evolution of positive energy levels with magnetic field for (a) a square QD with side length $L = 70$ nm and (b) a circular QD with radius $R = 35$ nm, created with a confining mass of $\Delta_{0} = 1$ eV. The interlayer potential is $U = 20$ meV. SOC values as in Fig. \ref{fig:supp_02}. Blue (orange) full (dashed) lines correspond to the case with skew hoppings $\gamma_3$ and $\gamma_4$ included (excluded). Each figure has a window where the spin projection $\langle S_z \rangle$ is indicated by the plot color. The approximate sizes of the lowest energy spin anticrossing gap (at around $B=1$ T) with and without skew hoppings respectively read: for the square QD $2.158$ $\mu$eV and $0.002$ $\mu$eV; for the circular QD both on the order of $0.1$ neV.}
    \label{fig:supp_03}
\end{figure}

\begin{figure}
    \centering
    \includegraphics[width=0.9\linewidth]{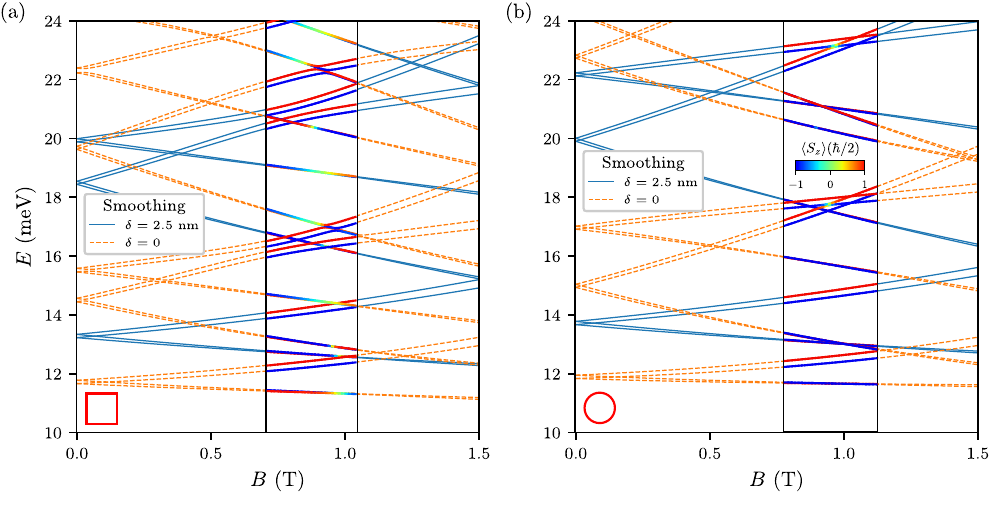}
    \caption{Evolution of positive energy levels with magnetic field for (a) a square QD and (b) a circular QD. Blue solid lines correspond to a smoothing of the confining potential with $\delta = 2.5$ nm, whereas dashed orange lines have $\delta = 0$ nm. Each panel displays a window where the spin projection $\langle S_z \rangle$ of QD levels is indicated. Other parameters as in Fig. \ref{fig:supp_03}.}
    \label{fig:supp_04}
\end{figure}

\begin{figure}
    \centering
    \includegraphics[]{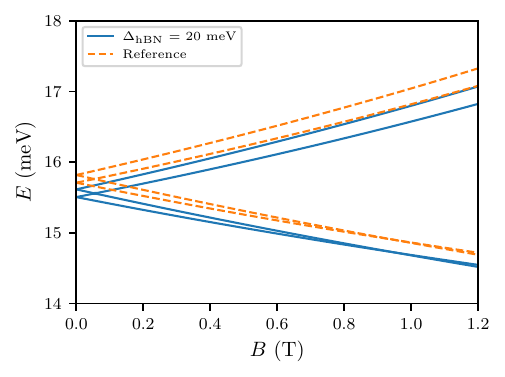}
    \caption{Energy-level evolution in magnetic field for a circular QD with $R = 30$ nm subject to a sublattice-staggered potential induced by hBN. The reference level spectrum is shown in dashed lines for comparison. Other QD parameters as in Fig. \ref{fig:supp_04}.}
    \label{fig:supp_05}
\end{figure}

\begin{figure}
    \centering
    \includegraphics[width=0.9\linewidth]{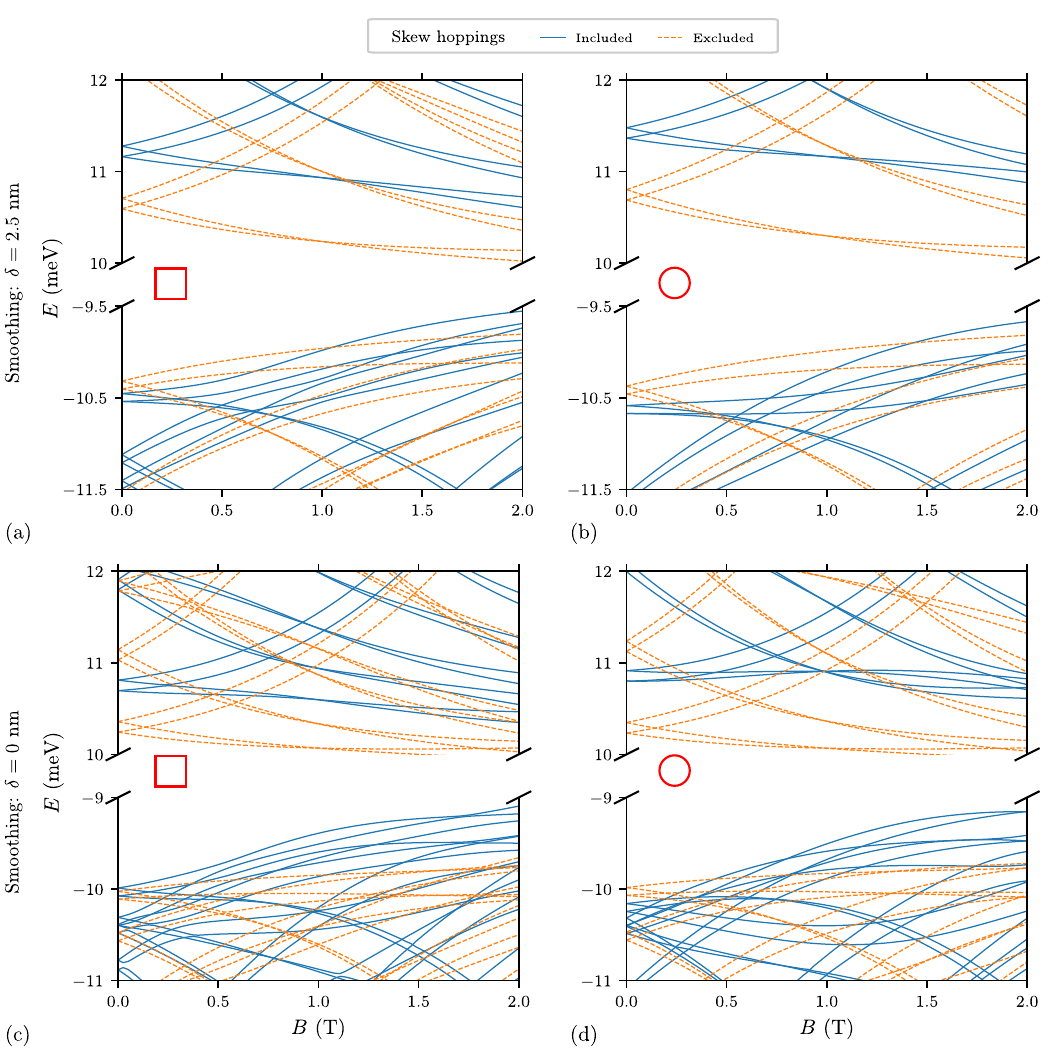}
    \caption{Energy level evolution in magnetic field for a square QD with side length $L = 100$ nm (left column) and a circular QD with radius $R = 50$ nm (right column), created with a confining mass of $\Delta_{0} = 1$ eV. The smoothing parameter of the confinement is $\delta = 2.5$ $(0)$ nm in the top (bottom) row. The homogeneous perpendicular electric field is $U = 20$ meV. The proximitized (top) BLG layer has a spin-valley coupling $\lambda_{\text{sv}} = -0.1$ meV and no Rashba SOC (for computational efficiency). Blue (orange) full (dashed) lines correspond to the case with skew hoppings $\gamma_3$ and $\gamma_4$ included (excluded).}
    \label{fig:supp_06}
\end{figure}

\subsection{Larger radius behavior: role of QD geometry}
In Ref. \cite{long_paper}, we performed a comprehensive study of circular BLG QDs using both continuum and lattice (tight-binding) models. Here, we adopt a \textit{square} geometry to more closely reflect experimental works such as Ref. \cite{Banszerus2020}. Figure \ref{fig:supp_06}(a) shows the QD spectrum of a QD identical to the one considered in the main text, but with a larger side length of $100$ nm, instead of $70$ nm. Also for the larger QD, the desired level crossing appears at accessible fields (around $1$ T) and is relatively well isolated at around $11$ meV. 

The circular QD with smoothed edges shows a qualitatively similar behavior [Fig. \ref{fig:supp_06}(b)]. However, for sharp edges, the low-energy behavior (with skew hoppings included) becomes less intuitive; see panels (c) and (d). Specifically, there is a bunching of levels displaying a non-monotonic evolution with $B$. Notably, for large circular QDs, these results show that the crossing levels do not have a downward slope until larger magnetic fields and the level crossing at around $1$ T is no longer well isolated. This behavior can be traced back to the trigonal warping of the bulk bands, which appears at low energies when the $\gamma_3$ hopping is taking into account in the model. The lower energy-level spacing for a larger QD makes this effect particularly pronounced. In contrast, for the more realistic square geometry used in the main text, the basic features of the level crossing hosting a 'clock qubit' are robust with respect to variations in dot size and model parameters.  

\section{Spin-anticrossing Selection Rules for Circular QDs}
\label{sec:selec_rules}

Here, we provide the spin-anticrossing selection rules for continuum QD models where the total angular momentum is a good quantum number. The Rashba SOC  Hamiltonian in the valley-isotropic basis \cite{long_paper} is
\begin{equation}
    \mathcal{H}_{\text{R}} = \frac{\lambda_{\text{R}}(\theta)}{2} e^{i\frac{\alpha_{\text{R}}(\theta)}{2} s_{z}} \Big[ (\tau_{0}\mathcal{L}_{0} + \tau_{z}\mathcal{L}_{z}) \sigma_{x} s_{y} - (\tau_{z}\mathcal{L}_{0} + \tau_{0}\mathcal{L}_{z}) \sigma_{y} s_{x} \Big] e^{-i\frac{\alpha_{\text{R}}(\theta)}{2} s_{z}},
\end{equation}
where $\{\mathcal{L}_{i}\}$, $\{\tau_{i}\}$, $\{\sigma_{i}\}$, and $\{s_{i}\}$ are the Pauli matrices supplemented with identity associated to the layer, valley, sublattice, and spin degrees of freedom, respectively, $\lambda_{\text{R}}(\theta)$ is the twist-dependent proximity-induced Rashba SOC magnitude, and $\alpha_{\text{R}}(\theta)$ is the twist-dependent Rashba phase, with $\theta$ denoting the twist angle between the proximitized graphene layer and TMD.  

The avoided gap due to Rashba SOC is (to first order) given by $\Delta_R=|\bra{\tau,m',s'} \mathcal{H}_{\text{R}} \ket{\tau,m,s}|$, where we note the states must belong to the same valley since Rashba SOC is an intravalley spin-flip hopping mechanism. The Rashba matrix elements can be straightforwardly evaluated by considering the sublattice-spin structure of $\mathcal{H}_{\text{R}} $ together with the generic form of unperturbed position-space wavefunctions of models with rotational symmetry \cite{long_paper}
\begin{equation}
    \psi_{s\tau}(\mathbf{r}) \equiv  \langle \mathbf r|\tau,m,s\rangle =e^{im \theta} (\phi_{1s\tau}(r), ie^{i\theta} \phi_{2s\tau}(r),\phi_{3s\tau}(r), ie^{-i\theta} \phi_{4s\tau}(r))^{\text{T}},
\end{equation}
yielding  
\begin{equation}
    \bra{\tau,m',s'} \mathcal{H}_{\text{R}} \ket{\tau,m,s} = 2 \lambda_{\text{R}} \int_{\mathcal{A}} d^{2}r \begin{cases}
        - e^{-i\alpha_{\text{R}}} e^{i\theta(m-m'+1)}\phi_{A\downarrow}^{*} \phi_{B\uparrow}^{\null}, &\tau = K, s = \uparrow, s' = \downarrow
        \\
        - e^{i\alpha_{\text{R}}} e^{i\theta(m-m'-1)}\phi_{B\uparrow}^{*} \phi_{A\downarrow}^{\null}, &\tau = K, s = \downarrow, s' = \uparrow
        \\
        e^{-i\alpha_{\text{R}}} e^{i\theta(m-m'+1)}\phi_{B\downarrow}^{*} \phi_{A\uparrow}^{\null}, &\tau = K', s = \uparrow, s' = \downarrow
        \\
        e^{i\alpha_{\text{R}}} e^{i\theta(m-m'-1)}\phi_{A\uparrow}^{*} \phi_{B\downarrow}^{\null}, &\tau = K', s = \downarrow, s' = \uparrow
    \end{cases},
\end{equation}
where $\mathcal{A}$ is the area of the QD and we have suppressed the radial argument of the $\phi_{\sigma s}(r)$ functions for ease of notation. These integrals vanish upon integration of $\theta$ unless $m' = m +\text{sgn}(s)$ and $s' = -s$. These define the spin-anticrossing selection rules for circular geometries. 

\section{Phonon-limited $T_{1}$-relaxation time}
\label{sec:EPC}

The low-temperature energy-relaxation rate due to phonon emission, $T_1^{-1}$, is 
\begin{equation}
\frac{1}{T_{1}}=\frac{2\pi}{\hbar}\,\sum_{\lambda,\mathbf{q}}|\langle1,n_{\mathbf{q},\lambda}=0|H^{\lambda}_{\text{e-p}}(\mathbf{q})|0,n_{\mathbf{q},\lambda}=1\rangle|^{2}\delta(\hbar\Omega^{\lambda}_{\mathbf{q}}-\Delta_{R})\,,    
\label{eq:FermiGolden}
\end{equation}
where $\{|1\rangle,|0\rangle\}$ denote the qubit eigenstates, $\Delta_{R}=E_{1}-E_{0}$ is the energy (Rashba) gap, $\{(\mathbf{q},\lambda\}\}$ labels the phonon mode, $H^{\lambda}_{\text{e-p}}(\mathbf{q})$ is the electron-phonon coupling (EPC) Hamiltonian (see below), $n_{\mathbf{q},\lambda}$ is the phonon occupation number,
\begin{equation}
\Omega^{\lambda}_{\mathbf{q}}=v_{\lambda}q\,,\qquad\begin{cases}
v_{\text{TA}}\approx1.3\times10^{4}\,m/s\\
v_{\text{LA}}\approx2.1\times10^{4}\,m/s
\end{cases}   
\end{equation}
is the TA/LA graphene phonon frequency in the low-$\mathbf{q}$ limit, $v_{\lambda}$ is the phonon velocity and $\lambda=\text{TA, LA}$ denote transverse acoustic and longitudinal acoustic branches. We neglect flexural acoustic modes with polarization perpendicular to the plane, and hereafter focus exclusively on in-plane phonons resulting from atomic displacement of carbon atoms within each layer of BLG. 

To obtain the tight-binding EPC Hamiltonian, we consider the effects of nearest-neighbor (spin-conserving) hopping modulation (i.e. bond-length mechanism) and the deformation potential usually treated within a continuum approach \cite{Suzuura_2002,Banszerus_2025}. Contributions from direct spin-lattice coupling mechanisms (mediated via either intrinsic or proximity-induced SOC) are sub-leading and their inclusion is not required.

The EPC Hamiltonian reads $H_{\text{e-p}}=\sum_{\lambda=\text{L,T}}\left[\left.H^{\lambda}_{\text{e-p}}\right|_{\text{DP}}+\left.H^{\lambda}_{\text{e-p}}\right|_{\text{n.n.}}\right]$, where

\begin{equation}
\left.H^{\lambda}_{\text{e-p}}\right|_{\text{n.n.}}=-\frac{\beta_{1}}{a^{2}_{\text{CC}}}\,\sum_{s,l}\sum_{\langle i,j\rangle}\left[\left.t^{AB}_{ij,ss}e^{i\varphi^{AB}_{ij}}\right|_{\text{eq}}\,\boldsymbol{\delta}^{AB}_{ij}\cdot\left(\mathbf{u}^{\lambda,B}_{j}-\mathbf{u}^{\lambda,A}_{i}\right)a^{\dagger}_{ils}b_{jls}+\text{h.c.}\right],
\label{eq:HPC_BL}
\end{equation}

\begin{equation}
 \left.H^{\lambda}_{\text{e-p}}\right|_{\text{DP}}=\frac{2g_{0}}{3a^{2}_{\text{CC}}}\,\sum_{i,l,s}\sum_{j\in N_{i}}\left[\boldsymbol{\delta}^{AB}_{ij}\cdot\left(\mathbf{u}^{\lambda,B}_{j}-\mathbf{u}^{\lambda,A}_{i}\right)a^{\dagger}_{ils}a_{ils}+(A\rightarrow B)\right].   
 \label{eq:HPC_DP}
\end{equation}

Here, $a_{\text{CC}}$ is the equilibrium bond length, $\beta_1$ is the dimensionless Grüneisen-like electron-phonon parameter, $g_0$ is the deformation potential, $ \boldsymbol{\delta}^{\sigma\bar{\sigma}}_{ij}=\mathbf{r}^{\bar{\sigma}}_{j}-\mathbf{r}^{\sigma}_{i}$ is the connecting vector between sites $i\in\sigma$  and $j\in\bar{\sigma}$ with $\bar{\sigma}$ the opposite sublattice to $\sigma$, $t^{AB}_{ij,ss}$ is the nearest-neighbor hopping (spin-conserving) amplitude between sites $i,j$ and $\varphi^{AB}_{ij}$ is the Peierls phase accounting for an out-of-plane magnetic field  [see Eq. (\ref{eq:Peierls_substitution})]. Furthermore, $\mathbf{u}^{\lambda,\sigma}_{i}$ is the displacement vector of atoms away from their equilibrium positions, and $N_{i}$ in Eq. \ref{eq:HPC_DP} denotes the nearest neighbours of site $i$. 

To quantize the EPC Hamiltonian, we make use of the canonical mode expansion
\begin{equation}
\mathbf{\hat{u}}^{\lambda,\sigma}_{i}=\sum_{\mathbf{q}}\sqrt{\frac{\hbar}{2N_{\text{u.c.}}M_{\text{C}}\Omega^{\lambda}_{\mathbf{q}}}}\,\left[\mathbf{e}^{\sigma}_{\mathbf{q}\text{ }}(\mathbf{R}_{i})c_{\mathbf{q},\lambda}+\text{h.c.}\right], 
\end{equation}
where $c_{\textbf{q},\lambda}$ is the annihilation operator of a ($\lambda,\textbf{q}$)-phonon, $M_C$ is the carbon mass, $N_{\text{u.c.}}$ is the number of   unit cells and $\mathbf{e}^{\sigma}_{\mathbf{q}\text{ }}(\mathbf{R}_{i})$ are the usual polarization vectors of the canonical modes describing in-phase layer motion, namely,

\begin{equation}
\mathbf{e}^{\sigma}_{\mathbf{q},\text{LA}}(\mathbf{R})	=\frac{1}{2}\,e^{i\mathbf{q}\cdot(\mathbf{R}+\delta\mathbf{r}_{\sigma})}\,\frac{\mathbf{q}}{|\mathbf{q}|}\,,\,\,\,\,\,\,\mathbf{e}^{\sigma}_{\mathbf{q},\text{TA}}(\mathbf{R})	=\frac{1}{2}\,e^{i\mathbf{q}\cdot(\mathbf{R}+\delta\mathbf{r}_{\sigma})}\,\frac{\mathbf{q}_{\perp}}{|\mathbf{q}|}\,,
\end{equation}
normalized per BLG unit cell. Here,  $\mathbf{R}$ is the unit-cell position vector and $\delta\mathbf{r}_{\sigma}$ is the $\sigma$-site position within the unit cell ($\sigma=A_{1},B_{1},A_{2},B_{2}$).  We plug these expressions into Eqs. (\ref{eq:HPC_BL})-(\ref{eq:HPC_DP}) in order to quantize the relative displacements, and using Eq. (\ref{eq:FermiGolden}), we arrive at

\begin{equation}
\frac{1}{T_{1}}=\frac{1}{16\pi\hbar}\,\frac{A_{\text{u.c.}}}{a^{4}_{\text{CC}}M_{\text{C}}}\,\left(1+n_{B}(\Delta_{R},T)\right)\,\sum_{\lambda}\frac{1}{v^{2}_{\lambda}}\int^{2\pi}_{0}d\theta\,|\langle1|\left(\hat{\Omega}_{0\lambda}+\hat{\Omega}_{1\lambda}\right)|0\rangle|^{2},  
\label{eq:T1f}
\end{equation}
with
\begin{equation}
 \hat{\Omega}_{0\lambda}=\frac{2g_{0}}{3}\sum_{i}\sum_{l,s}\left[e^{i\mathbf{q}_{\lambda,\theta}\cdot\mathbf{x}^{A}_{i}}\,\Xi^{\lambda lA}_{\mathbf{q}_{\lambda,\theta}[i]}\,a^{\dagger}_{isl}a_{isl}+(A\rightarrow B)\right]\,,   
\end{equation}
\begin{equation}
\hat{\Omega}_{1\lambda}=-\beta_{1}t_{0}\sum_{\langle i,j\rangle}\sum_{l,s}\left[e^{i\mathbf{q}_{\lambda,\theta}\cdot\mathbf{x}^{A}_{i}}\,e^{i\varphi^{AB}_{ij}}\,\Phi^{\lambda lA}_{\mathbf{q}_{\lambda,\theta}[ij]}\,a^{\dagger}_{isl}b_{jsl}+(A\longleftrightarrow B)\right]\,,    
\end{equation}
\begin{equation}
\Xi^{\lambda l\sigma}_{\mathbf{q}_{\lambda,\theta}[i]}=\sum_{j\in N_{i}}\Phi^{\lambda l\sigma}_{\mathbf{q}_{\lambda,\theta}[ij]}\,, \, \,  \, \, \, \, \, \, \,\text{with} \, \, \, \, \, \, \, \Phi^{\lambda l\sigma}_{\mathbf{q}_{\lambda,\theta}[ij]}=\left.\left(e^{i\mathbf{q}_{\lambda,\theta}\cdot\boldsymbol{\delta}^{\sigma\sigma^{\prime}}_{ij}}-1\right)\left(\boldsymbol{\delta}^{\sigma\sigma^{\prime}}_{ij}\cdot\hat{\mathbf{\boldsymbol{\xi}}}_{\mathbf{q}_{\theta},\lambda}\right)\right|_{\sigma=\sigma[i,l];\sigma^{\prime}=\sigma[j,l]},      
\end{equation}
where $T$ is the temperature, $n_{B}$ is the phonon occupation factor, $t_0$ denotes the equilibrium nearest-neighbor hopping, $\mathbf{q}_{\lambda,\theta}=\frac{\Delta_{R}}{\hbar v_{\lambda}}\left(\cos\theta_{\mathbf{q}},\sin\theta_{\mathbf{q}}\right)$, $\mathbf{q}^{T}_{\lambda,\theta} \perp \mathbf{q}_{\lambda,\theta} $, $\hat{\mathbf{\boldsymbol{\xi}}}_{\mathbf{q},\lambda}\equiv\mathbf{q}/q$ for $\lambda=\text{LA}$ and $\hat{\mathbf{\boldsymbol{\xi}}}_{\mathbf{q},\lambda}\equiv\mathbf{q}^{\perp}/q$ for $\lambda=\text{TA}$. Equation (\ref{eq:T1f}) is evaluated numerically using the exact eigenstates of the proximitized BLG QD.

    \end{widetext}
   

\begin{thebibliography}{80}%
\makeatletter
\providecommand \@ifxundefined [1]{%
 \@ifx{#1\undefined}
}%
\providecommand \@ifnum [1]{%
 \ifnum #1\expandafter \@firstoftwo
 \else \expandafter \@secondoftwo
 \fi
}%
\providecommand \@ifx [1]{%
 \ifx #1\expandafter \@firstoftwo
 \else \expandafter \@secondoftwo
 \fi
}%
\providecommand \natexlab [1]{#1}%
\providecommand \enquote  [1]{``#1''}%
\providecommand \bibnamefont  [1]{#1}%
\providecommand \bibfnamefont [1]{#1}%
\providecommand \citenamefont [1]{#1}%
\providecommand \href@noop [0]{\@secondoftwo}%
\providecommand \href [0]{\begingroup \@sanitize@url \@href}%
\providecommand \@href[1]{\@@startlink{#1}\@@href}%
\providecommand \@@href[1]{\endgroup#1\@@endlink}%
\providecommand \@sanitize@url [0]{\catcode `\\12\catcode `\$12\catcode `\&12\catcode `\#12\catcode `\^12\catcode `\_12\catcode `\%12\relax}%
\providecommand \@@startlink[1]{}%
\providecommand \@@endlink[0]{}%
\providecommand \url  [0]{\begingroup\@sanitize@url \@url }%
\providecommand \@url [1]{\endgroup\@href {#1}{\urlprefix }}%
\providecommand \urlprefix  [0]{URL }%
\providecommand \Eprint [0]{\href }%
\providecommand \doibase [0]{https://doi.org/}%
\providecommand \selectlanguage [0]{\@gobble}%
\providecommand \bibinfo  [0]{\@secondoftwo}%
\providecommand \bibfield  [0]{\@secondoftwo}%
\providecommand \translation [1]{[#1]}%
\providecommand \BibitemOpen [0]{}%
\providecommand \bibitemStop [0]{}%
\providecommand \bibitemNoStop [0]{.\EOS\space}%
\providecommand \EOS [0]{\spacefactor3000\relax}%
\providecommand \BibitemShut  [1]{\csname bibitem#1\endcsname}%
\let\auto@bib@innerbib\@empty
\bibitem [{\citenamefont {Burkard}\ \emph {et~al.}(2023)\citenamefont {Burkard}, \citenamefont {Ladd}, \citenamefont {Pan}, \citenamefont {Nichol},\ and\ \citenamefont {Petta}}]{Burkard_review_23}%
  \BibitemOpen
  \bibfield  {author} {\bibinfo {author} {\bibfnamefont {G.}~\bibnamefont {Burkard}}, \bibinfo {author} {\bibfnamefont {T.~D.}\ \bibnamefont {Ladd}}, \bibinfo {author} {\bibfnamefont {A.}~\bibnamefont {Pan}}, \bibinfo {author} {\bibfnamefont {J.~M.}\ \bibnamefont {Nichol}},\ and\ \bibinfo {author} {\bibfnamefont {J.~R.}\ \bibnamefont {Petta}},\ }\href {https://doi.org/10.1103/RevModPhys.95.025003} {\bibfield  {journal} {\bibinfo  {journal} {Rev. Mod. Phys.}\ }\textbf {\bibinfo {volume} {95}},\ \bibinfo {pages} {025003} (\bibinfo {year} {2023})}\BibitemShut {NoStop}%
\bibitem [{\citenamefont {Hanson}\ \emph {et~al.}(2007)\citenamefont {Hanson}, \citenamefont {Kouwenhoven}, \citenamefont {Petta}, \citenamefont {Tarucha},\ and\ \citenamefont {Vandersypen}}]{Hanson2007}%
  \BibitemOpen
  \bibfield  {author} {\bibinfo {author} {\bibfnamefont {R.}~\bibnamefont {Hanson}}, \bibinfo {author} {\bibfnamefont {L.~P.}\ \bibnamefont {Kouwenhoven}}, \bibinfo {author} {\bibfnamefont {J.~R.}\ \bibnamefont {Petta}}, \bibinfo {author} {\bibfnamefont {S.}~\bibnamefont {Tarucha}},\ and\ \bibinfo {author} {\bibfnamefont {L.~M.~K.}\ \bibnamefont {Vandersypen}},\ }\href {https://doi.org/10.1103/RevModPhys.79.1217} {\bibfield  {journal} {\bibinfo  {journal} {Rev. Mod. Phys.}\ }\textbf {\bibinfo {volume} {79}},\ \bibinfo {pages} {1217} (\bibinfo {year} {2007})}\BibitemShut {NoStop}%
\bibitem [{\citenamefont {Mizuochi}\ \emph {et~al.}(2009)\citenamefont {Mizuochi}, \citenamefont {Neumann}, \citenamefont {Rempp}, \citenamefont {Beck}, \citenamefont {Jacques}, \citenamefont {Siyushev}, \citenamefont {Nakamura}, \citenamefont {Twitchen}, \citenamefont {Watanabe}, \citenamefont {Yamasaki}, \citenamefont {Jelezko},\ and\ \citenamefont {Wrachtrup}}]{Mizuochi2009}%
  \BibitemOpen
  \bibfield  {author} {\bibinfo {author} {\bibfnamefont {N.}~\bibnamefont {Mizuochi}}, \bibinfo {author} {\bibfnamefont {P.}~\bibnamefont {Neumann}}, \bibinfo {author} {\bibfnamefont {F.}~\bibnamefont {Rempp}}, \bibinfo {author} {\bibfnamefont {J.}~\bibnamefont {Beck}}, \bibinfo {author} {\bibfnamefont {V.}~\bibnamefont {Jacques}}, \bibinfo {author} {\bibfnamefont {P.}~\bibnamefont {Siyushev}}, \bibinfo {author} {\bibfnamefont {K.}~\bibnamefont {Nakamura}}, \bibinfo {author} {\bibfnamefont {D.~J.}\ \bibnamefont {Twitchen}}, \bibinfo {author} {\bibfnamefont {H.}~\bibnamefont {Watanabe}}, \bibinfo {author} {\bibfnamefont {S.}~\bibnamefont {Yamasaki}}, \bibinfo {author} {\bibfnamefont {F.}~\bibnamefont {Jelezko}},\ and\ \bibinfo {author} {\bibfnamefont {J.}~\bibnamefont {Wrachtrup}},\ }\href {https://doi.org/10.1103/PhysRevB.80.041201} {\bibfield  {journal} {\bibinfo  {journal} {Phys. Rev. B}\ }\textbf {\bibinfo {volume} {80}},\ \bibinfo {pages} {041201} (\bibinfo {year} {2009})}\BibitemShut {NoStop}%
\bibitem [{\citenamefont {Fischer}\ \emph {et~al.}(2009)\citenamefont {Fischer}, \citenamefont {Trauzettel},\ and\ \citenamefont {Loss}}]{Fischer_2009}%
  \BibitemOpen
  \bibfield  {author} {\bibinfo {author} {\bibfnamefont {J.}~\bibnamefont {Fischer}}, \bibinfo {author} {\bibfnamefont {B.}~\bibnamefont {Trauzettel}},\ and\ \bibinfo {author} {\bibfnamefont {D.}~\bibnamefont {Loss}},\ }\href {https://doi.org/10.1103/PhysRevB.80.155401} {\bibfield  {journal} {\bibinfo  {journal} {Phys. Rev. B}\ }\textbf {\bibinfo {volume} {80}},\ \bibinfo {pages} {155401} (\bibinfo {year} {2009})}\BibitemShut {NoStop}%
\bibitem [{\citenamefont {Hamada}\ \emph {et~al.}(1992)\citenamefont {Hamada}, \citenamefont {Sawada},\ and\ \citenamefont {Oshiyama}}]{Namada_1992}%
  \BibitemOpen
  \bibfield  {author} {\bibinfo {author} {\bibfnamefont {N.}~\bibnamefont {Hamada}}, \bibinfo {author} {\bibfnamefont {S.-i.}\ \bibnamefont {Sawada}},\ and\ \bibinfo {author} {\bibfnamefont {A.}~\bibnamefont {Oshiyama}},\ }\href {https://doi.org/10.1103/PhysRevLett.68.1579} {\bibfield  {journal} {\bibinfo  {journal} {Phys. Rev. Lett.}\ }\textbf {\bibinfo {volume} {68}},\ \bibinfo {pages} {1579} (\bibinfo {year} {1992})}\BibitemShut {NoStop}%
\bibitem [{\citenamefont {Saito}\ \emph {et~al.}(1992)\citenamefont {Saito}, \citenamefont {Fujita}, \citenamefont {Dresselhaus},\ and\ \citenamefont {Dresselhaus}}]{Saito_1992}%
  \BibitemOpen
  \bibfield  {author} {\bibinfo {author} {\bibfnamefont {R.}~\bibnamefont {Saito}}, \bibinfo {author} {\bibfnamefont {M.}~\bibnamefont {Fujita}}, \bibinfo {author} {\bibfnamefont {G.}~\bibnamefont {Dresselhaus}},\ and\ \bibinfo {author} {\bibfnamefont {M.~S.}\ \bibnamefont {Dresselhaus}},\ }\href {https://doi.org/10.1063/1.107080} {\bibfield  {journal} {\bibinfo  {journal} {Applied Physics Letters}\ }\textbf {\bibinfo {volume} {60}},\ \bibinfo {pages} {2204} (\bibinfo {year} {1992})}\BibitemShut {NoStop}%
\bibitem [{\citenamefont {Bockrath}\ \emph {et~al.}(1997)\citenamefont {Bockrath}, \citenamefont {Cobden}, \citenamefont {McEuen}, \citenamefont {Chopra}, \citenamefont {Zettl}, \citenamefont {Thess},\ and\ \citenamefont {Smalley}}]{Bockrath1997}%
  \BibitemOpen
  \bibfield  {author} {\bibinfo {author} {\bibfnamefont {M.}~\bibnamefont {Bockrath}}, \bibinfo {author} {\bibfnamefont {D.~H.}\ \bibnamefont {Cobden}}, \bibinfo {author} {\bibfnamefont {P.~L.}\ \bibnamefont {McEuen}}, \bibinfo {author} {\bibfnamefont {N.~G.}\ \bibnamefont {Chopra}}, \bibinfo {author} {\bibfnamefont {A.}~\bibnamefont {Zettl}}, \bibinfo {author} {\bibfnamefont {A.}~\bibnamefont {Thess}},\ and\ \bibinfo {author} {\bibfnamefont {R.~E.}\ \bibnamefont {Smalley}},\ }\href {https://doi.org/10.1126/science.275.5308.1922} {\bibfield  {journal} {\bibinfo  {journal} {Science}\ }\textbf {\bibinfo {volume} {275}},\ \bibinfo {pages} {1922} (\bibinfo {year} {1997})}\BibitemShut {NoStop}%
\bibitem [{\citenamefont {Tans}\ \emph {et~al.}(1997)\citenamefont {Tans}, \citenamefont {Devoret}, \citenamefont {Dai}, \citenamefont {Thess}, \citenamefont {Smalley}, \citenamefont {Geerligs},\ and\ \citenamefont {Dekker}}]{Tans1997}%
  \BibitemOpen
  \bibfield  {author} {\bibinfo {author} {\bibfnamefont {S.~J.}\ \bibnamefont {Tans}}, \bibinfo {author} {\bibfnamefont {M.~H.}\ \bibnamefont {Devoret}}, \bibinfo {author} {\bibfnamefont {H.}~\bibnamefont {Dai}}, \bibinfo {author} {\bibfnamefont {A.}~\bibnamefont {Thess}}, \bibinfo {author} {\bibfnamefont {R.~E.}\ \bibnamefont {Smalley}}, \bibinfo {author} {\bibfnamefont {L.~J.}\ \bibnamefont {Geerligs}},\ and\ \bibinfo {author} {\bibfnamefont {C.}~\bibnamefont {Dekker}},\ }\href {https://doi.org/10.1038/386474a0} {\bibfield  {journal} {\bibinfo  {journal} {Nature}\ }\textbf {\bibinfo {volume} {386}},\ \bibinfo {pages} {474} (\bibinfo {year} {1997})}\BibitemShut {NoStop}%
\bibitem [{\citenamefont {Laird}\ \emph {et~al.}(2013)\citenamefont {Laird}, \citenamefont {Pei},\ and\ \citenamefont {Kouwenhoven}}]{Laird_2013}%
  \BibitemOpen
  \bibfield  {author} {\bibinfo {author} {\bibfnamefont {E.~A.}\ \bibnamefont {Laird}}, \bibinfo {author} {\bibfnamefont {F.}~\bibnamefont {Pei}},\ and\ \bibinfo {author} {\bibfnamefont {L.~P.}\ \bibnamefont {Kouwenhoven}},\ }\href {https://doi.org/10.1038/nnano.2013.140} {\bibfield  {journal} {\bibinfo  {journal} {Nature Nanotechnology}\ }\textbf {\bibinfo {volume} {8}},\ \bibinfo {pages} {565} (\bibinfo {year} {2013})}\BibitemShut {NoStop}%
\bibitem [{\citenamefont {Pei}\ \emph {et~al.}(2017)\citenamefont {Pei}, \citenamefont {P\'alyi}, \citenamefont {Mergenthaler}, \citenamefont {Ares}, \citenamefont {Mavalankar}, \citenamefont {Warner}, \citenamefont {Briggs},\ and\ \citenamefont {Laird}}]{Pei2017}%
  \BibitemOpen
  \bibfield  {author} {\bibinfo {author} {\bibfnamefont {T.}~\bibnamefont {Pei}}, \bibinfo {author} {\bibfnamefont {A.}~\bibnamefont {P\'alyi}}, \bibinfo {author} {\bibfnamefont {M.}~\bibnamefont {Mergenthaler}}, \bibinfo {author} {\bibfnamefont {N.}~\bibnamefont {Ares}}, \bibinfo {author} {\bibfnamefont {A.}~\bibnamefont {Mavalankar}}, \bibinfo {author} {\bibfnamefont {J.~H.}\ \bibnamefont {Warner}}, \bibinfo {author} {\bibfnamefont {G.~A.~D.}\ \bibnamefont {Briggs}},\ and\ \bibinfo {author} {\bibfnamefont {E.~A.}\ \bibnamefont {Laird}},\ }\href {https://doi.org/10.1103/PhysRevLett.118.177701} {\bibfield  {journal} {\bibinfo  {journal} {Phys. Rev. Lett.}\ }\textbf {\bibinfo {volume} {118}},\ \bibinfo {pages} {177701} (\bibinfo {year} {2017})}\BibitemShut {NoStop}%
\bibitem [{\citenamefont {Cubaynes}\ \emph {et~al.}(2019)\citenamefont {Cubaynes}, \citenamefont {Delbecq}, \citenamefont {Dartiailh}, \citenamefont {Assouly}, \citenamefont {Desjardins}, \citenamefont {Contamin}, \citenamefont {Bruhat}, \citenamefont {Leghtas}, \citenamefont {Mallet}, \citenamefont {Cottet},\ and\ \citenamefont {Kontos}}]{Cubaynes2019}%
  \BibitemOpen
  \bibfield  {author} {\bibinfo {author} {\bibfnamefont {T.}~\bibnamefont {Cubaynes}}, \bibinfo {author} {\bibfnamefont {M.~R.}\ \bibnamefont {Delbecq}}, \bibinfo {author} {\bibfnamefont {M.~C.}\ \bibnamefont {Dartiailh}}, \bibinfo {author} {\bibfnamefont {R.}~\bibnamefont {Assouly}}, \bibinfo {author} {\bibfnamefont {M.~M.}\ \bibnamefont {Desjardins}}, \bibinfo {author} {\bibfnamefont {L.~C.}\ \bibnamefont {Contamin}}, \bibinfo {author} {\bibfnamefont {L.~E.}\ \bibnamefont {Bruhat}}, \bibinfo {author} {\bibfnamefont {Z.}~\bibnamefont {Leghtas}}, \bibinfo {author} {\bibfnamefont {F.}~\bibnamefont {Mallet}}, \bibinfo {author} {\bibfnamefont {A.}~\bibnamefont {Cottet}},\ and\ \bibinfo {author} {\bibfnamefont {T.}~\bibnamefont {Kontos}},\ }\href {https://doi.org/10.1038/s41534-019-0169-4} {\bibfield  {journal} {\bibinfo  {journal} {npj Quantum Information}\ }\textbf {\bibinfo {volume} {5}},\ \bibinfo {pages} {47} (\bibinfo {year} {2019})}\BibitemShut {NoStop}%
\bibitem [{\citenamefont {Neukelmance}\ \emph {et~al.}(2025)\citenamefont {Neukelmance}, \citenamefont {Hue}, \citenamefont {Schaeverbeke}, \citenamefont {Jarjat}, \citenamefont {Th{\'e}ry}, \citenamefont {Craquelin}, \citenamefont {Legrand}, \citenamefont {Cubaynes}, \citenamefont {Abulizi}, \citenamefont {Becdelievre}, \citenamefont {El~Abbassi}, \citenamefont {Larrouy}, \citenamefont {Ourak}, \citenamefont {Stefani}, \citenamefont {Sulpizio}, \citenamefont {Cottet}, \citenamefont {Desjardins}, \citenamefont {Kontos},\ and\ \citenamefont {Delbecq}}]{Neukelmance2025}%
  \BibitemOpen
  \bibfield  {author} {\bibinfo {author} {\bibfnamefont {B.}~\bibnamefont {Neukelmance}}, \bibinfo {author} {\bibfnamefont {B.}~\bibnamefont {Hue}}, \bibinfo {author} {\bibfnamefont {Q.}~\bibnamefont {Schaeverbeke}}, \bibinfo {author} {\bibfnamefont {L.}~\bibnamefont {Jarjat}}, \bibinfo {author} {\bibfnamefont {A.}~\bibnamefont {Th{\'e}ry}}, \bibinfo {author} {\bibfnamefont {J.}~\bibnamefont {Craquelin}}, \bibinfo {author} {\bibfnamefont {W.}~\bibnamefont {Legrand}}, \bibinfo {author} {\bibfnamefont {T.}~\bibnamefont {Cubaynes}}, \bibinfo {author} {\bibfnamefont {G.}~\bibnamefont {Abulizi}}, \bibinfo {author} {\bibfnamefont {J.}~\bibnamefont {Becdelievre}}, \bibinfo {author} {\bibfnamefont {M.}~\bibnamefont {El~Abbassi}}, \bibinfo {author} {\bibfnamefont {A.}~\bibnamefont {Larrouy}}, \bibinfo {author} {\bibfnamefont {K.~F.}\ \bibnamefont {Ourak}}, \bibinfo {author} {\bibfnamefont {D.}~\bibnamefont {Stefani}}, \bibinfo {author} {\bibfnamefont {J.~A.}\ \bibnamefont {Sulpizio}}, \bibinfo {author} {\bibfnamefont
  {A.}~\bibnamefont {Cottet}}, \bibinfo {author} {\bibfnamefont {M.~M.}\ \bibnamefont {Desjardins}}, \bibinfo {author} {\bibfnamefont {T.}~\bibnamefont {Kontos}},\ and\ \bibinfo {author} {\bibfnamefont {M.~R.}\ \bibnamefont {Delbecq}},\ }\href {https://doi.org/10.1038/s41467-025-60952-6} {\bibfield  {journal} {\bibinfo  {journal} {Nature Communications}\ }\textbf {\bibinfo {volume} {16}},\ \bibinfo {pages} {5636} (\bibinfo {year} {2025})}\BibitemShut {NoStop}%
\bibitem [{\citenamefont {Eich}\ \emph {et~al.}(2018)\citenamefont {Eich}, \citenamefont {Herman}, \citenamefont {Pisoni}, \citenamefont {Overweg}, \citenamefont {Kurzmann}, \citenamefont {Lee}, \citenamefont {Rickhaus}, \citenamefont {Watanabe}, \citenamefont {Taniguchi}, \citenamefont {Sigrist}, \citenamefont {Ihn},\ and\ \citenamefont {Ensslin}}]{Eich2018}%
  \BibitemOpen
  \bibfield  {author} {\bibinfo {author} {\bibfnamefont {M.}~\bibnamefont {Eich}}, \bibinfo {author} {\bibfnamefont {F.~c.~v.}\ \bibnamefont {Herman}}, \bibinfo {author} {\bibfnamefont {R.}~\bibnamefont {Pisoni}}, \bibinfo {author} {\bibfnamefont {H.}~\bibnamefont {Overweg}}, \bibinfo {author} {\bibfnamefont {A.}~\bibnamefont {Kurzmann}}, \bibinfo {author} {\bibfnamefont {Y.}~\bibnamefont {Lee}}, \bibinfo {author} {\bibfnamefont {P.}~\bibnamefont {Rickhaus}}, \bibinfo {author} {\bibfnamefont {K.}~\bibnamefont {Watanabe}}, \bibinfo {author} {\bibfnamefont {T.}~\bibnamefont {Taniguchi}}, \bibinfo {author} {\bibfnamefont {M.}~\bibnamefont {Sigrist}}, \bibinfo {author} {\bibfnamefont {T.}~\bibnamefont {Ihn}},\ and\ \bibinfo {author} {\bibfnamefont {K.}~\bibnamefont {Ensslin}},\ }\href {https://doi.org/10.1103/PhysRevX.8.031023} {\bibfield  {journal} {\bibinfo  {journal} {Phys. Rev. X}\ }\textbf {\bibinfo {volume} {8}},\ \bibinfo {pages} {031023} (\bibinfo {year} {2018})}\BibitemShut {NoStop}%
\bibitem [{\citenamefont {Kurzmann}\ \emph {et~al.}(2019{\natexlab{a}})\citenamefont {Kurzmann}, \citenamefont {Overweg}, \citenamefont {Eich}, \citenamefont {Pally}, \citenamefont {Rickhaus}, \citenamefont {Pisoni}, \citenamefont {Lee}, \citenamefont {Watanabe}, \citenamefont {Taniguchi}, \citenamefont {Ihn},\ and\ \citenamefont {Ensslin}}]{Kurzmann2019a}%
  \BibitemOpen
  \bibfield  {author} {\bibinfo {author} {\bibfnamefont {A.}~\bibnamefont {Kurzmann}}, \bibinfo {author} {\bibfnamefont {H.}~\bibnamefont {Overweg}}, \bibinfo {author} {\bibfnamefont {M.}~\bibnamefont {Eich}}, \bibinfo {author} {\bibfnamefont {A.}~\bibnamefont {Pally}}, \bibinfo {author} {\bibfnamefont {P.}~\bibnamefont {Rickhaus}}, \bibinfo {author} {\bibfnamefont {R.}~\bibnamefont {Pisoni}}, \bibinfo {author} {\bibfnamefont {Y.}~\bibnamefont {Lee}}, \bibinfo {author} {\bibfnamefont {K.}~\bibnamefont {Watanabe}}, \bibinfo {author} {\bibfnamefont {T.}~\bibnamefont {Taniguchi}}, \bibinfo {author} {\bibfnamefont {T.}~\bibnamefont {Ihn}},\ and\ \bibinfo {author} {\bibfnamefont {K.}~\bibnamefont {Ensslin}},\ }\href {https://doi.org/10.1021/acs.nanolett.9b01617} {\bibfield  {journal} {\bibinfo  {journal} {Nano Letters}\ }\textbf {\bibinfo {volume} {19}},\ \bibinfo {pages} {5216} (\bibinfo {year} {2019}{\natexlab{a}})}\BibitemShut {NoStop}%
\bibitem [{\citenamefont {Kurzmann}\ \emph {et~al.}(2019{\natexlab{b}})\citenamefont {Kurzmann}, \citenamefont {Eich}, \citenamefont {Overweg}, \citenamefont {Mangold}, \citenamefont {Herman}, \citenamefont {Rickhaus}, \citenamefont {Pisoni}, \citenamefont {Lee}, \citenamefont {Garreis}, \citenamefont {Tong}, \citenamefont {Watanabe}, \citenamefont {Taniguchi}, \citenamefont {Ensslin},\ and\ \citenamefont {Ihn}}]{Kurzmann2019b}%
  \BibitemOpen
  \bibfield  {author} {\bibinfo {author} {\bibfnamefont {A.}~\bibnamefont {Kurzmann}}, \bibinfo {author} {\bibfnamefont {M.}~\bibnamefont {Eich}}, \bibinfo {author} {\bibfnamefont {H.}~\bibnamefont {Overweg}}, \bibinfo {author} {\bibfnamefont {M.}~\bibnamefont {Mangold}}, \bibinfo {author} {\bibfnamefont {F.}~\bibnamefont {Herman}}, \bibinfo {author} {\bibfnamefont {P.}~\bibnamefont {Rickhaus}}, \bibinfo {author} {\bibfnamefont {R.}~\bibnamefont {Pisoni}}, \bibinfo {author} {\bibfnamefont {Y.}~\bibnamefont {Lee}}, \bibinfo {author} {\bibfnamefont {R.}~\bibnamefont {Garreis}}, \bibinfo {author} {\bibfnamefont {C.}~\bibnamefont {Tong}}, \bibinfo {author} {\bibfnamefont {K.}~\bibnamefont {Watanabe}}, \bibinfo {author} {\bibfnamefont {T.}~\bibnamefont {Taniguchi}}, \bibinfo {author} {\bibfnamefont {K.}~\bibnamefont {Ensslin}},\ and\ \bibinfo {author} {\bibfnamefont {T.}~\bibnamefont {Ihn}},\ }\href {https://doi.org/10.1103/PhysRevLett.123.026803} {\bibfield  {journal} {\bibinfo  {journal} {Phys. Rev. Lett.}\
  }\textbf {\bibinfo {volume} {123}},\ \bibinfo {pages} {026803} (\bibinfo {year} {2019}{\natexlab{b}})}\BibitemShut {NoStop}%
\bibitem [{\citenamefont {Banszerus}\ \emph {et~al.}(2020)\citenamefont {Banszerus}, \citenamefont {Rothstein}, \citenamefont {Fabian}, \citenamefont {M{\"o}ller}, \citenamefont {Icking}, \citenamefont {Trellenkamp}, \citenamefont {Lentz}, \citenamefont {Neumaier}, \citenamefont {Watanabe}, \citenamefont {Taniguchi}, \citenamefont {Libisch}, \citenamefont {Volk},\ and\ \citenamefont {Stampfer}}]{Banszerus2020}%
  \BibitemOpen
  \bibfield  {author} {\bibinfo {author} {\bibfnamefont {L.}~\bibnamefont {Banszerus}}, \bibinfo {author} {\bibfnamefont {A.}~\bibnamefont {Rothstein}}, \bibinfo {author} {\bibfnamefont {T.}~\bibnamefont {Fabian}}, \bibinfo {author} {\bibfnamefont {S.}~\bibnamefont {M{\"o}ller}}, \bibinfo {author} {\bibfnamefont {E.}~\bibnamefont {Icking}}, \bibinfo {author} {\bibfnamefont {S.}~\bibnamefont {Trellenkamp}}, \bibinfo {author} {\bibfnamefont {F.}~\bibnamefont {Lentz}}, \bibinfo {author} {\bibfnamefont {D.}~\bibnamefont {Neumaier}}, \bibinfo {author} {\bibfnamefont {K.}~\bibnamefont {Watanabe}}, \bibinfo {author} {\bibfnamefont {T.}~\bibnamefont {Taniguchi}}, \bibinfo {author} {\bibfnamefont {F.}~\bibnamefont {Libisch}}, \bibinfo {author} {\bibfnamefont {C.}~\bibnamefont {Volk}},\ and\ \bibinfo {author} {\bibfnamefont {C.}~\bibnamefont {Stampfer}},\ }\href {https://doi.org/10.1021/acs.nanolett.0c03227} {\bibfield  {journal} {\bibinfo  {journal} {Nano Letters}\ }\textbf {\bibinfo {volume} {20}},\ \bibinfo {pages}
  {7709} (\bibinfo {year} {2020})}\BibitemShut {NoStop}%
\bibitem [{\citenamefont {Banszerus}\ \emph {et~al.}(2022)\citenamefont {Banszerus}, \citenamefont {Hecker}, \citenamefont {M\"{o}ller}, \citenamefont {Icking}, \citenamefont {Watanabe}, \citenamefont {Taniguchi}, \citenamefont {Volk},\ and\ \citenamefont {Stampfer}}]{Banszerus2022}%
  \BibitemOpen
  \bibfield  {author} {\bibinfo {author} {\bibfnamefont {L.}~\bibnamefont {Banszerus}}, \bibinfo {author} {\bibfnamefont {K.}~\bibnamefont {Hecker}}, \bibinfo {author} {\bibfnamefont {S.}~\bibnamefont {M\"{o}ller}}, \bibinfo {author} {\bibfnamefont {E.}~\bibnamefont {Icking}}, \bibinfo {author} {\bibfnamefont {K.}~\bibnamefont {Watanabe}}, \bibinfo {author} {\bibfnamefont {T.}~\bibnamefont {Taniguchi}}, \bibinfo {author} {\bibfnamefont {C.}~\bibnamefont {Volk}},\ and\ \bibinfo {author} {\bibfnamefont {C.}~\bibnamefont {Stampfer}},\ }\href {https://doi.org/10.1038/s41467-022-31231-5} {\bibfield  {journal} {\bibinfo  {journal} {Nature Commun.}\ }\textbf {\bibinfo {volume} {13}},\ \bibinfo {pages} {3637} (\bibinfo {year} {2022})}\BibitemShut {NoStop}%
\bibitem [{\citenamefont {G\"achter}\ \emph {et~al.}(2022)\citenamefont {G\"achter}, \citenamefont {Garreis}, \citenamefont {Gerber}, \citenamefont {Ruckriegel}, \citenamefont {Tong}, \citenamefont {Kratochwil}, \citenamefont {de~Vries}, \citenamefont {Kurzmann}, \citenamefont {Watanabe}, \citenamefont {Taniguchi}, \citenamefont {Ihn}, \citenamefont {Ensslin},\ and\ \citenamefont {Huang}}]{Gachter2022}%
  \BibitemOpen
  \bibfield  {author} {\bibinfo {author} {\bibfnamefont {L.~M.}\ \bibnamefont {G\"achter}}, \bibinfo {author} {\bibfnamefont {R.}~\bibnamefont {Garreis}}, \bibinfo {author} {\bibfnamefont {J.~D.}\ \bibnamefont {Gerber}}, \bibinfo {author} {\bibfnamefont {M.~J.}\ \bibnamefont {Ruckriegel}}, \bibinfo {author} {\bibfnamefont {C.}~\bibnamefont {Tong}}, \bibinfo {author} {\bibfnamefont {B.}~\bibnamefont {Kratochwil}}, \bibinfo {author} {\bibfnamefont {F.~K.}\ \bibnamefont {de~Vries}}, \bibinfo {author} {\bibfnamefont {A.}~\bibnamefont {Kurzmann}}, \bibinfo {author} {\bibfnamefont {K.}~\bibnamefont {Watanabe}}, \bibinfo {author} {\bibfnamefont {T.}~\bibnamefont {Taniguchi}}, \bibinfo {author} {\bibfnamefont {T.}~\bibnamefont {Ihn}}, \bibinfo {author} {\bibfnamefont {K.}~\bibnamefont {Ensslin}},\ and\ \bibinfo {author} {\bibfnamefont {W.~W.}\ \bibnamefont {Huang}},\ }\href {https://doi.org/10.1103/PRXQuantum.3.020343} {\bibfield  {journal} {\bibinfo  {journal} {PRX Quantum}\ }\textbf {\bibinfo {volume} {3}},\
  \bibinfo {pages} {020343} (\bibinfo {year} {2022})}\BibitemShut {NoStop}%
\bibitem [{\citenamefont {Hecker}\ \emph {et~al.}(2023)\citenamefont {Hecker}, \citenamefont {Banszerus}, \citenamefont {Sch{\"a}pers}, \citenamefont {M{\"o}ller}, \citenamefont {Peters}, \citenamefont {Icking}, \citenamefont {Watanabe}, \citenamefont {Taniguchi}, \citenamefont {Volk},\ and\ \citenamefont {Stampfer}}]{Hecker2023}%
  \BibitemOpen
  \bibfield  {author} {\bibinfo {author} {\bibfnamefont {K.}~\bibnamefont {Hecker}}, \bibinfo {author} {\bibfnamefont {L.}~\bibnamefont {Banszerus}}, \bibinfo {author} {\bibfnamefont {A.}~\bibnamefont {Sch{\"a}pers}}, \bibinfo {author} {\bibfnamefont {S.}~\bibnamefont {M{\"o}ller}}, \bibinfo {author} {\bibfnamefont {A.}~\bibnamefont {Peters}}, \bibinfo {author} {\bibfnamefont {E.}~\bibnamefont {Icking}}, \bibinfo {author} {\bibfnamefont {K.}~\bibnamefont {Watanabe}}, \bibinfo {author} {\bibfnamefont {T.}~\bibnamefont {Taniguchi}}, \bibinfo {author} {\bibfnamefont {C.}~\bibnamefont {Volk}},\ and\ \bibinfo {author} {\bibfnamefont {C.}~\bibnamefont {Stampfer}},\ }\href {https://doi.org/10.1038/s41467-023-43541-3} {\bibfield  {journal} {\bibinfo  {journal} {Nature Communications}\ }\textbf {\bibinfo {volume} {14}},\ \bibinfo {pages} {7911} (\bibinfo {year} {2023})}\BibitemShut {NoStop}%
\bibitem [{\citenamefont {Duprez}\ \emph {et~al.}(2024)\citenamefont {Duprez}, \citenamefont {Cances}, \citenamefont {Omahen}, \citenamefont {Masseroni}, \citenamefont {Ruckriegel}, \citenamefont {Adam}, \citenamefont {Tong}, \citenamefont {Garreis}, \citenamefont {Gerber}, \citenamefont {Huang}, \citenamefont {G{\"a}chter}, \citenamefont {Watanabe}, \citenamefont {Taniguchi}, \citenamefont {Ihn},\ and\ \citenamefont {Ensslin}}]{Duprez2024}%
  \BibitemOpen
  \bibfield  {author} {\bibinfo {author} {\bibfnamefont {H.}~\bibnamefont {Duprez}}, \bibinfo {author} {\bibfnamefont {S.}~\bibnamefont {Cances}}, \bibinfo {author} {\bibfnamefont {A.}~\bibnamefont {Omahen}}, \bibinfo {author} {\bibfnamefont {M.}~\bibnamefont {Masseroni}}, \bibinfo {author} {\bibfnamefont {M.~J.}\ \bibnamefont {Ruckriegel}}, \bibinfo {author} {\bibfnamefont {C.}~\bibnamefont {Adam}}, \bibinfo {author} {\bibfnamefont {C.}~\bibnamefont {Tong}}, \bibinfo {author} {\bibfnamefont {R.}~\bibnamefont {Garreis}}, \bibinfo {author} {\bibfnamefont {J.~D.}\ \bibnamefont {Gerber}}, \bibinfo {author} {\bibfnamefont {W.}~\bibnamefont {Huang}}, \bibinfo {author} {\bibfnamefont {L.}~\bibnamefont {G{\"a}chter}}, \bibinfo {author} {\bibfnamefont {K.}~\bibnamefont {Watanabe}}, \bibinfo {author} {\bibfnamefont {T.}~\bibnamefont {Taniguchi}}, \bibinfo {author} {\bibfnamefont {T.}~\bibnamefont {Ihn}},\ and\ \bibinfo {author} {\bibfnamefont {K.}~\bibnamefont {Ensslin}},\ }\href
  {https://doi.org/10.1038/s41467-024-54121-4} {\bibfield  {journal} {\bibinfo  {journal} {Nature Communications}\ }\textbf {\bibinfo {volume} {15}},\ \bibinfo {pages} {9717} (\bibinfo {year} {2024})}\BibitemShut {NoStop}%
\bibitem [{\citenamefont {Tong}\ \emph {et~al.}(2022)\citenamefont {Tong}, \citenamefont {Kurzmann}, \citenamefont {Garreis}, \citenamefont {Huang}, \citenamefont {Jele}, \citenamefont {Eich}, \citenamefont {Ginzburg}, \citenamefont {Mittag}, \citenamefont {Watanabe}, \citenamefont {Taniguchi}, \citenamefont {Ensslin},\ and\ \citenamefont {Ihn}}]{Tong_2022}%
  \BibitemOpen
  \bibfield  {author} {\bibinfo {author} {\bibfnamefont {C.}~\bibnamefont {Tong}}, \bibinfo {author} {\bibfnamefont {A.}~\bibnamefont {Kurzmann}}, \bibinfo {author} {\bibfnamefont {R.}~\bibnamefont {Garreis}}, \bibinfo {author} {\bibfnamefont {W.~W.}\ \bibnamefont {Huang}}, \bibinfo {author} {\bibfnamefont {S.}~\bibnamefont {Jele}}, \bibinfo {author} {\bibfnamefont {M.}~\bibnamefont {Eich}}, \bibinfo {author} {\bibfnamefont {L.}~\bibnamefont {Ginzburg}}, \bibinfo {author} {\bibfnamefont {C.}~\bibnamefont {Mittag}}, \bibinfo {author} {\bibfnamefont {K.}~\bibnamefont {Watanabe}}, \bibinfo {author} {\bibfnamefont {T.}~\bibnamefont {Taniguchi}}, \bibinfo {author} {\bibfnamefont {K.}~\bibnamefont {Ensslin}},\ and\ \bibinfo {author} {\bibfnamefont {T.}~\bibnamefont {Ihn}},\ }\href {https://doi.org/10.1103/PhysRevLett.128.067702} {\bibfield  {journal} {\bibinfo  {journal} {Phys. Rev. Lett.}\ }\textbf {\bibinfo {volume} {128}},\ \bibinfo {pages} {067702} (\bibinfo {year} {2022})}\BibitemShut {NoStop}%
\bibitem [{\citenamefont {Banszerus}\ \emph {et~al.}(2023)\citenamefont {Banszerus}, \citenamefont {M{\"o}ller}, \citenamefont {Hecker}, \citenamefont {Icking}, \citenamefont {Watanabe}, \citenamefont {Taniguchi}, \citenamefont {Hassler}, \citenamefont {Volk},\ and\ \citenamefont {Stampfer}}]{Banszerus2023}%
  \BibitemOpen
  \bibfield  {author} {\bibinfo {author} {\bibfnamefont {L.}~\bibnamefont {Banszerus}}, \bibinfo {author} {\bibfnamefont {S.}~\bibnamefont {M{\"o}ller}}, \bibinfo {author} {\bibfnamefont {K.}~\bibnamefont {Hecker}}, \bibinfo {author} {\bibfnamefont {E.}~\bibnamefont {Icking}}, \bibinfo {author} {\bibfnamefont {K.}~\bibnamefont {Watanabe}}, \bibinfo {author} {\bibfnamefont {T.}~\bibnamefont {Taniguchi}}, \bibinfo {author} {\bibfnamefont {F.}~\bibnamefont {Hassler}}, \bibinfo {author} {\bibfnamefont {C.}~\bibnamefont {Volk}},\ and\ \bibinfo {author} {\bibfnamefont {C.}~\bibnamefont {Stampfer}},\ }\href {https://doi.org/10.1038/s41586-023-05953-5} {\bibfield  {journal} {\bibinfo  {journal} {Nature}\ }\textbf {\bibinfo {volume} {618}},\ \bibinfo {pages} {51} (\bibinfo {year} {2023})}\BibitemShut {NoStop}%
\bibitem [{\citenamefont {Garreis}\ \emph {et~al.}(2024)\citenamefont {Garreis}, \citenamefont {Tong}, \citenamefont {Terle}, \citenamefont {Ruckriegel}, \citenamefont {Gerber}, \citenamefont {G{\"a}chter}, \citenamefont {Watanabe}, \citenamefont {Taniguchi}, \citenamefont {Ihn}, \citenamefont {Ensslin},\ and\ \citenamefont {Huang}}]{Garreis2024}%
  \BibitemOpen
  \bibfield  {author} {\bibinfo {author} {\bibfnamefont {R.}~\bibnamefont {Garreis}}, \bibinfo {author} {\bibfnamefont {C.}~\bibnamefont {Tong}}, \bibinfo {author} {\bibfnamefont {J.}~\bibnamefont {Terle}}, \bibinfo {author} {\bibfnamefont {M.~J.}\ \bibnamefont {Ruckriegel}}, \bibinfo {author} {\bibfnamefont {J.~D.}\ \bibnamefont {Gerber}}, \bibinfo {author} {\bibfnamefont {L.~M.}\ \bibnamefont {G{\"a}chter}}, \bibinfo {author} {\bibfnamefont {K.}~\bibnamefont {Watanabe}}, \bibinfo {author} {\bibfnamefont {T.}~\bibnamefont {Taniguchi}}, \bibinfo {author} {\bibfnamefont {T.}~\bibnamefont {Ihn}}, \bibinfo {author} {\bibfnamefont {K.}~\bibnamefont {Ensslin}},\ and\ \bibinfo {author} {\bibfnamefont {W.~W.}\ \bibnamefont {Huang}},\ }\href {https://doi.org/10.1038/s41567-023-02334-7} {\bibfield  {journal} {\bibinfo  {journal} {Nature Physics}\ }\textbf {\bibinfo {volume} {20}},\ \bibinfo {pages} {428} (\bibinfo {year} {2024})}\BibitemShut {NoStop}%
\bibitem [{\citenamefont {Adam}\ \emph {et~al.}(2025)\citenamefont {Adam}, \citenamefont {Duprez}, \citenamefont {Lehmann}, \citenamefont {Yglesias}, \citenamefont {Denisov}, \citenamefont {Cances}, \citenamefont {Ruckriegel}, \citenamefont {Masseroni}, \citenamefont {Tong}, \citenamefont {Huang}, \citenamefont {Kealhofer}, \citenamefont {Garreis}, \citenamefont {Watanabe}, \citenamefont {Taniguchi}, \citenamefont {Ensslin},\ and\ \citenamefont {Ihn}}]{Adam2025}%
  \BibitemOpen
  \bibfield  {author} {\bibinfo {author} {\bibfnamefont {C.}~\bibnamefont {Adam}}, \bibinfo {author} {\bibfnamefont {H.}~\bibnamefont {Duprez}}, \bibinfo {author} {\bibfnamefont {N.}~\bibnamefont {Lehmann}}, \bibinfo {author} {\bibfnamefont {A.}~\bibnamefont {Yglesias}}, \bibinfo {author} {\bibfnamefont {A.~O.}\ \bibnamefont {Denisov}}, \bibinfo {author} {\bibfnamefont {S.}~\bibnamefont {Cances}}, \bibinfo {author} {\bibfnamefont {M.~J.}\ \bibnamefont {Ruckriegel}}, \bibinfo {author} {\bibfnamefont {M.}~\bibnamefont {Masseroni}}, \bibinfo {author} {\bibfnamefont {C.}~\bibnamefont {Tong}}, \bibinfo {author} {\bibfnamefont {W.}~\bibnamefont {Huang}}, \bibinfo {author} {\bibfnamefont {D.}~\bibnamefont {Kealhofer}}, \bibinfo {author} {\bibfnamefont {R.}~\bibnamefont {Garreis}}, \bibinfo {author} {\bibfnamefont {K.}~\bibnamefont {Watanabe}}, \bibinfo {author} {\bibfnamefont {T.}~\bibnamefont {Taniguchi}}, \bibinfo {author} {\bibfnamefont {K.}~\bibnamefont {Ensslin}},\ and\ \bibinfo {author} {\bibfnamefont
  {T.}~\bibnamefont {Ihn}},\ }\href {https://doi.org/10.1103/vbbj-138r} {\bibfield  {journal} {\bibinfo  {journal} {Phys. Rev. Lett.}\ }\textbf {\bibinfo {volume} {135}},\ \bibinfo {pages} {126202} (\bibinfo {year} {2025})}\BibitemShut {NoStop}%
\bibitem [{\citenamefont {Petta}\ \emph {et~al.}(2005)\citenamefont {Petta}, \citenamefont {Johnson}, \citenamefont {Taylor}, \citenamefont {Laird}, \citenamefont {Yacoby}, \citenamefont {Lukin}, \citenamefont {Marcus}, \citenamefont {Hanson},\ and\ \citenamefont {Gossard}}]{Petta_2005}%
  \BibitemOpen
  \bibfield  {author} {\bibinfo {author} {\bibfnamefont {J.~R.}\ \bibnamefont {Petta}}, \bibinfo {author} {\bibfnamefont {A.~C.}\ \bibnamefont {Johnson}}, \bibinfo {author} {\bibfnamefont {J.~M.}\ \bibnamefont {Taylor}}, \bibinfo {author} {\bibfnamefont {E.~A.}\ \bibnamefont {Laird}}, \bibinfo {author} {\bibfnamefont {A.}~\bibnamefont {Yacoby}}, \bibinfo {author} {\bibfnamefont {M.~D.}\ \bibnamefont {Lukin}}, \bibinfo {author} {\bibfnamefont {C.~M.}\ \bibnamefont {Marcus}}, \bibinfo {author} {\bibfnamefont {M.~P.}\ \bibnamefont {Hanson}},\ and\ \bibinfo {author} {\bibfnamefont {A.~C.}\ \bibnamefont {Gossard}},\ }\href {https://doi.org/10.1126/science.1116955} {\bibfield  {journal} {\bibinfo  {journal} {Science}\ }\textbf {\bibinfo {volume} {309}},\ \bibinfo {pages} {2180} (\bibinfo {year} {2005})}\BibitemShut {NoStop}%
\bibitem [{\citenamefont {Koppens}\ \emph {et~al.}(2006)\citenamefont {Koppens}, \citenamefont {Buizert}, \citenamefont {Tielrooij}, \citenamefont {Vink}, \citenamefont {Nowack}, \citenamefont {Meunier}, \citenamefont {Kouwenhoven},\ and\ \citenamefont {Vandersypen}}]{Koppens_2006}%
  \BibitemOpen
  \bibfield  {author} {\bibinfo {author} {\bibfnamefont {F.~H.~L.}\ \bibnamefont {Koppens}}, \bibinfo {author} {\bibfnamefont {C.}~\bibnamefont {Buizert}}, \bibinfo {author} {\bibfnamefont {K.~J.}\ \bibnamefont {Tielrooij}}, \bibinfo {author} {\bibfnamefont {I.~T.}\ \bibnamefont {Vink}}, \bibinfo {author} {\bibfnamefont {K.~C.}\ \bibnamefont {Nowack}}, \bibinfo {author} {\bibfnamefont {T.}~\bibnamefont {Meunier}}, \bibinfo {author} {\bibfnamefont {L.~P.}\ \bibnamefont {Kouwenhoven}},\ and\ \bibinfo {author} {\bibfnamefont {L.~M.~K.}\ \bibnamefont {Vandersypen}},\ }\href {https://doi.org/10.1038/nature05065} {\bibfield  {journal} {\bibinfo  {journal} {Nature}\ }\textbf {\bibinfo {volume} {442}},\ \bibinfo {pages} {766} (\bibinfo {year} {2006})}\BibitemShut {NoStop}%
\bibitem [{\citenamefont {Gerber}\ \emph {et~al.}(2025)\citenamefont {Gerber}, \citenamefont {Ersoy}, \citenamefont {Masseroni}, \citenamefont {Niese}, \citenamefont {Laumer}, \citenamefont {Denisov}, \citenamefont {Duprez}, \citenamefont {Huang}, \citenamefont {Adam}, \citenamefont {Ostertag}, \citenamefont {Tong}, \citenamefont {Taniguchi}, \citenamefont {Watanabe}, \citenamefont {Fal'ko}, \citenamefont {Ihn}, \citenamefont {Ensslin},\ and\ \citenamefont {Knothe}}]{Gerber_2025}%
  \BibitemOpen
  \bibfield  {author} {\bibinfo {author} {\bibfnamefont {J.~D.}\ \bibnamefont {Gerber}}, \bibinfo {author} {\bibfnamefont {E.}~\bibnamefont {Ersoy}}, \bibinfo {author} {\bibfnamefont {M.}~\bibnamefont {Masseroni}}, \bibinfo {author} {\bibfnamefont {M.}~\bibnamefont {Niese}}, \bibinfo {author} {\bibfnamefont {M.}~\bibnamefont {Laumer}}, \bibinfo {author} {\bibfnamefont {A.~O.}\ \bibnamefont {Denisov}}, \bibinfo {author} {\bibfnamefont {H.}~\bibnamefont {Duprez}}, \bibinfo {author} {\bibfnamefont {W.~W.}\ \bibnamefont {Huang}}, \bibinfo {author} {\bibfnamefont {C.}~\bibnamefont {Adam}}, \bibinfo {author} {\bibfnamefont {L.}~\bibnamefont {Ostertag}}, \bibinfo {author} {\bibfnamefont {C.}~\bibnamefont {Tong}}, \bibinfo {author} {\bibfnamefont {T.}~\bibnamefont {Taniguchi}}, \bibinfo {author} {\bibfnamefont {K.}~\bibnamefont {Watanabe}}, \bibinfo {author} {\bibfnamefont {V.~I.}\ \bibnamefont {Fal'ko}}, \bibinfo {author} {\bibfnamefont {T.}~\bibnamefont {Ihn}}, \bibinfo {author} {\bibfnamefont {K.}~\bibnamefont
  {Ensslin}},\ and\ \bibinfo {author} {\bibfnamefont {A.}~\bibnamefont {Knothe}},\ }\href {https://doi.org/10.1021/acs.nanolett.5c02309} {\bibfield  {journal} {\bibinfo  {journal} {Nano Letters}\ }\textbf {\bibinfo {volume} {25}},\ \bibinfo {pages} {12480} (\bibinfo {year} {2025})}\BibitemShut {NoStop}%
\bibitem [{\citenamefont {Dulisch}\ \emph {et~al.}(2025)\citenamefont {Dulisch}, \citenamefont {Emmerich}, \citenamefont {Icking}, \citenamefont {Hecker}, \citenamefont {M{\"o}ller}, \citenamefont {M{\"u}ller}, \citenamefont {Watanabe}, \citenamefont {Taniguchi}, \citenamefont {Volk},\ and\ \citenamefont {Stampfer}}]{Dulisch_2025}%
  \BibitemOpen
  \bibfield  {author} {\bibinfo {author} {\bibfnamefont {H.}~\bibnamefont {Dulisch}}, \bibinfo {author} {\bibfnamefont {D.}~\bibnamefont {Emmerich}}, \bibinfo {author} {\bibfnamefont {E.}~\bibnamefont {Icking}}, \bibinfo {author} {\bibfnamefont {K.}~\bibnamefont {Hecker}}, \bibinfo {author} {\bibfnamefont {S.}~\bibnamefont {M{\"o}ller}}, \bibinfo {author} {\bibfnamefont {L.}~\bibnamefont {M{\"u}ller}}, \bibinfo {author} {\bibfnamefont {K.}~\bibnamefont {Watanabe}}, \bibinfo {author} {\bibfnamefont {T.}~\bibnamefont {Taniguchi}}, \bibinfo {author} {\bibfnamefont {C.}~\bibnamefont {Volk}},\ and\ \bibinfo {author} {\bibfnamefont {C.}~\bibnamefont {Stampfer}},\ }\href {https://doi.org/10.1021/acs.nanolett.5c02229} {\bibfield  {journal} {\bibinfo  {journal} {Nano Letters}\ }\textbf {\bibinfo {volume} {25}},\ \bibinfo {pages} {10549} (\bibinfo {year} {2025})}\BibitemShut {NoStop}%
\bibitem [{\citenamefont {van~den Berg}\ \emph {et~al.}(2013)\citenamefont {van~den Berg}, \citenamefont {Nadj-Perge}, \citenamefont {Pribiag}, \citenamefont {Plissard}, \citenamefont {Bakkers}, \citenamefont {Frolov},\ and\ \citenamefont {Kouwenhoven}}]{Berg_2013}%
  \BibitemOpen
  \bibfield  {author} {\bibinfo {author} {\bibfnamefont {J.~W.~G.}\ \bibnamefont {van~den Berg}}, \bibinfo {author} {\bibfnamefont {S.}~\bibnamefont {Nadj-Perge}}, \bibinfo {author} {\bibfnamefont {V.~S.}\ \bibnamefont {Pribiag}}, \bibinfo {author} {\bibfnamefont {S.~R.}\ \bibnamefont {Plissard}}, \bibinfo {author} {\bibfnamefont {E.~P. A.~M.}\ \bibnamefont {Bakkers}}, \bibinfo {author} {\bibfnamefont {S.~M.}\ \bibnamefont {Frolov}},\ and\ \bibinfo {author} {\bibfnamefont {L.~P.}\ \bibnamefont {Kouwenhoven}},\ }\href {https://doi.org/10.1103/PhysRevLett.110.066806} {\bibfield  {journal} {\bibinfo  {journal} {Phys. Rev. Lett.}\ }\textbf {\bibinfo {volume} {110}},\ \bibinfo {pages} {066806} (\bibinfo {year} {2013})}\BibitemShut {NoStop}%
\bibitem [{\citenamefont {Voisin}\ \emph {et~al.}(2016)\citenamefont {Voisin}, \citenamefont {Maurand}, \citenamefont {Barraud}, \citenamefont {Vinet}, \citenamefont {Jehl}, \citenamefont {Sanquer}, \citenamefont {Renard},\ and\ \citenamefont {De~Franceschi}}]{Voisin_2016}%
  \BibitemOpen
  \bibfield  {author} {\bibinfo {author} {\bibfnamefont {B.}~\bibnamefont {Voisin}}, \bibinfo {author} {\bibfnamefont {R.}~\bibnamefont {Maurand}}, \bibinfo {author} {\bibfnamefont {S.}~\bibnamefont {Barraud}}, \bibinfo {author} {\bibfnamefont {M.}~\bibnamefont {Vinet}}, \bibinfo {author} {\bibfnamefont {X.}~\bibnamefont {Jehl}}, \bibinfo {author} {\bibfnamefont {M.}~\bibnamefont {Sanquer}}, \bibinfo {author} {\bibfnamefont {J.}~\bibnamefont {Renard}},\ and\ \bibinfo {author} {\bibfnamefont {S.}~\bibnamefont {De~Franceschi}},\ }\href {https://doi.org/10.1021/acs.nanolett.5b02920} {\bibfield  {journal} {\bibinfo  {journal} {Nano Letters}\ }\textbf {\bibinfo {volume} {16}},\ \bibinfo {pages} {88} (\bibinfo {year} {2016})}\BibitemShut {NoStop}%
\bibitem [{\citenamefont {Watzinger}\ \emph {et~al.}(2018)\citenamefont {Watzinger}, \citenamefont {Kuku{\v c}ka}, \citenamefont {Vuku{\v s}i{\'c}}, \citenamefont {Gao}, \citenamefont {Wang}, \citenamefont {Sch{\"a}ffler}, \citenamefont {Zhang},\ and\ \citenamefont {Katsaros}}]{Watzinger_2018}%
  \BibitemOpen
  \bibfield  {author} {\bibinfo {author} {\bibfnamefont {H.}~\bibnamefont {Watzinger}}, \bibinfo {author} {\bibfnamefont {J.}~\bibnamefont {Kuku{\v c}ka}}, \bibinfo {author} {\bibfnamefont {L.}~\bibnamefont {Vuku{\v s}i{\'c}}}, \bibinfo {author} {\bibfnamefont {F.}~\bibnamefont {Gao}}, \bibinfo {author} {\bibfnamefont {T.}~\bibnamefont {Wang}}, \bibinfo {author} {\bibfnamefont {F.}~\bibnamefont {Sch{\"a}ffler}}, \bibinfo {author} {\bibfnamefont {J.-J.}\ \bibnamefont {Zhang}},\ and\ \bibinfo {author} {\bibfnamefont {G.}~\bibnamefont {Katsaros}},\ }\href {https://doi.org/10.1038/s41467-018-06418-4} {\bibfield  {journal} {\bibinfo  {journal} {Nature Communications}\ }\textbf {\bibinfo {volume} {9}},\ \bibinfo {pages} {3902} (\bibinfo {year} {2018})}\BibitemShut {NoStop}%
\bibitem [{\citenamefont {Froning}\ \emph {et~al.}(2021)\citenamefont {Froning}, \citenamefont {Camenzind}, \citenamefont {van~der Molen}, \citenamefont {Li}, \citenamefont {Bakkers}, \citenamefont {Zumb{\"u}hl},\ and\ \citenamefont {Braakman}}]{Froning_2021}%
  \BibitemOpen
  \bibfield  {author} {\bibinfo {author} {\bibfnamefont {F.~N.~M.}\ \bibnamefont {Froning}}, \bibinfo {author} {\bibfnamefont {L.~C.}\ \bibnamefont {Camenzind}}, \bibinfo {author} {\bibfnamefont {O.~A.~H.}\ \bibnamefont {van~der Molen}}, \bibinfo {author} {\bibfnamefont {A.}~\bibnamefont {Li}}, \bibinfo {author} {\bibfnamefont {E.~P. A.~M.}\ \bibnamefont {Bakkers}}, \bibinfo {author} {\bibfnamefont {D.~M.}\ \bibnamefont {Zumb{\"u}hl}},\ and\ \bibinfo {author} {\bibfnamefont {F.~R.}\ \bibnamefont {Braakman}},\ }\href {https://doi.org/10.1038/s41565-020-00828-6} {\bibfield  {journal} {\bibinfo  {journal} {Nature Nanotechnology}\ }\textbf {\bibinfo {volume} {16}},\ \bibinfo {pages} {308} (\bibinfo {year} {2021})}\BibitemShut {NoStop}%
\bibitem [{\citenamefont {Wang}\ \emph {et~al.}(2022)\citenamefont {Wang}, \citenamefont {Xu}, \citenamefont {Gao}, \citenamefont {Liu}, \citenamefont {Ma}, \citenamefont {Zhang}, \citenamefont {Wang}, \citenamefont {Cao}, \citenamefont {Wang}, \citenamefont {Zhang}, \citenamefont {Culcer}, \citenamefont {Hu}, \citenamefont {Jiang}, \citenamefont {Li}, \citenamefont {Guo},\ and\ \citenamefont {Guo}}]{Wang_2022}%
  \BibitemOpen
  \bibfield  {author} {\bibinfo {author} {\bibfnamefont {K.}~\bibnamefont {Wang}}, \bibinfo {author} {\bibfnamefont {G.}~\bibnamefont {Xu}}, \bibinfo {author} {\bibfnamefont {F.}~\bibnamefont {Gao}}, \bibinfo {author} {\bibfnamefont {H.}~\bibnamefont {Liu}}, \bibinfo {author} {\bibfnamefont {R.-L.}\ \bibnamefont {Ma}}, \bibinfo {author} {\bibfnamefont {X.}~\bibnamefont {Zhang}}, \bibinfo {author} {\bibfnamefont {Z.}~\bibnamefont {Wang}}, \bibinfo {author} {\bibfnamefont {G.}~\bibnamefont {Cao}}, \bibinfo {author} {\bibfnamefont {T.}~\bibnamefont {Wang}}, \bibinfo {author} {\bibfnamefont {J.-J.}\ \bibnamefont {Zhang}}, \bibinfo {author} {\bibfnamefont {D.}~\bibnamefont {Culcer}}, \bibinfo {author} {\bibfnamefont {X.}~\bibnamefont {Hu}}, \bibinfo {author} {\bibfnamefont {H.-W.}\ \bibnamefont {Jiang}}, \bibinfo {author} {\bibfnamefont {H.-O.}\ \bibnamefont {Li}}, \bibinfo {author} {\bibfnamefont {G.-C.}\ \bibnamefont {Guo}},\ and\ \bibinfo {author} {\bibfnamefont {G.-P.}\ \bibnamefont {Guo}},\ }\href
  {https://doi.org/10.1038/s41467-021-27880-7} {\bibfield  {journal} {\bibinfo  {journal} {Nature Communications}\ }\textbf {\bibinfo {volume} {13}},\ \bibinfo {pages} {206} (\bibinfo {year} {2022})}\BibitemShut {NoStop}%
\bibitem [{\citenamefont {Vion}\ \emph {et~al.}(2002)\citenamefont {Vion}, \citenamefont {Aassime}, \citenamefont {Cottet}, \citenamefont {Joyez}, \citenamefont {Pothier}, \citenamefont {Urbina}, \citenamefont {Esteve},\ and\ \citenamefont {Devoret}}]{Vion_2002}%
  \BibitemOpen
  \bibfield  {author} {\bibinfo {author} {\bibfnamefont {D.}~\bibnamefont {Vion}}, \bibinfo {author} {\bibfnamefont {A.}~\bibnamefont {Aassime}}, \bibinfo {author} {\bibfnamefont {A.}~\bibnamefont {Cottet}}, \bibinfo {author} {\bibfnamefont {P.}~\bibnamefont {Joyez}}, \bibinfo {author} {\bibfnamefont {H.}~\bibnamefont {Pothier}}, \bibinfo {author} {\bibfnamefont {C.}~\bibnamefont {Urbina}}, \bibinfo {author} {\bibfnamefont {D.}~\bibnamefont {Esteve}},\ and\ \bibinfo {author} {\bibfnamefont {M.~H.}\ \bibnamefont {Devoret}},\ }\href {https://doi.org/10.1126/science.1069372} {\bibfield  {journal} {\bibinfo  {journal} {Science}\ }\textbf {\bibinfo {volume} {296}},\ \bibinfo {pages} {886} (\bibinfo {year} {2002})}\BibitemShut {NoStop}%
\bibitem [{\citenamefont {Shiddiq}\ \emph {et~al.}(2016)\citenamefont {Shiddiq}, \citenamefont {Komijani}, \citenamefont {Duan}, \citenamefont {Gaita-Ari{\~n}o}, \citenamefont {Coronado},\ and\ \citenamefont {Hill}}]{Shiddiq_2016}%
  \BibitemOpen
  \bibfield  {author} {\bibinfo {author} {\bibfnamefont {M.}~\bibnamefont {Shiddiq}}, \bibinfo {author} {\bibfnamefont {D.}~\bibnamefont {Komijani}}, \bibinfo {author} {\bibfnamefont {Y.}~\bibnamefont {Duan}}, \bibinfo {author} {\bibfnamefont {A.}~\bibnamefont {Gaita-Ari{\~n}o}}, \bibinfo {author} {\bibfnamefont {E.}~\bibnamefont {Coronado}},\ and\ \bibinfo {author} {\bibfnamefont {S.}~\bibnamefont {Hill}},\ }\href {https://doi.org/10.1038/nature16984} {\bibfield  {journal} {\bibinfo  {journal} {Nature}\ }\textbf {\bibinfo {volume} {531}},\ \bibinfo {pages} {348} (\bibinfo {year} {2016})}\BibitemShut {NoStop}%
\bibitem [{\citenamefont {Collett}\ \emph {et~al.}(2020)\citenamefont {Collett}, \citenamefont {Santini}, \citenamefont {Carretta},\ and\ \citenamefont {Friedman}}]{Collett_2020}%
  \BibitemOpen
  \bibfield  {author} {\bibinfo {author} {\bibfnamefont {C.~A.}\ \bibnamefont {Collett}}, \bibinfo {author} {\bibfnamefont {P.}~\bibnamefont {Santini}}, \bibinfo {author} {\bibfnamefont {S.}~\bibnamefont {Carretta}},\ and\ \bibinfo {author} {\bibfnamefont {J.~R.}\ \bibnamefont {Friedman}},\ }\href {https://doi.org/10.1103/PhysRevResearch.2.032037} {\bibfield  {journal} {\bibinfo  {journal} {Phys. Rev. Res.}\ }\textbf {\bibinfo {volume} {2}},\ \bibinfo {pages} {032037(R)} (\bibinfo {year} {2020})}\BibitemShut {NoStop}%
\bibitem [{\citenamefont {Bayliss}\ \emph {et~al.}(2022)\citenamefont {Bayliss}, \citenamefont {Deb}, \citenamefont {Laorenza}, \citenamefont {Onizhuk}, \citenamefont {Galli}, \citenamefont {Freedman},\ and\ \citenamefont {Awschalom}}]{Bayliss_22}%
  \BibitemOpen
  \bibfield  {author} {\bibinfo {author} {\bibfnamefont {S.~L.}\ \bibnamefont {Bayliss}}, \bibinfo {author} {\bibfnamefont {P.}~\bibnamefont {Deb}}, \bibinfo {author} {\bibfnamefont {D.~W.}\ \bibnamefont {Laorenza}}, \bibinfo {author} {\bibfnamefont {M.}~\bibnamefont {Onizhuk}}, \bibinfo {author} {\bibfnamefont {G.}~\bibnamefont {Galli}}, \bibinfo {author} {\bibfnamefont {D.~E.}\ \bibnamefont {Freedman}},\ and\ \bibinfo {author} {\bibfnamefont {D.~D.}\ \bibnamefont {Awschalom}},\ }\href {https://doi.org/10.1103/PhysRevX.12.031028} {\bibfield  {journal} {\bibinfo  {journal} {Phys. Rev. X}\ }\textbf {\bibinfo {volume} {12}},\ \bibinfo {pages} {031028} (\bibinfo {year} {2022})}\BibitemShut {NoStop}%
\bibitem [{\citenamefont {Wolfowicz}\ \emph {et~al.}(2013)\citenamefont {Wolfowicz}, \citenamefont {Tyryshkin}, \citenamefont {George}, \citenamefont {Riemann}, \citenamefont {Abrosimov}, \citenamefont {Becker}, \citenamefont {Pohl}, \citenamefont {Thewalt}, \citenamefont {Lyon},\ and\ \citenamefont {Morton}}]{Wolfowicz_13}%
  \BibitemOpen
  \bibfield  {author} {\bibinfo {author} {\bibfnamefont {G.}~\bibnamefont {Wolfowicz}}, \bibinfo {author} {\bibfnamefont {A.~M.}\ \bibnamefont {Tyryshkin}}, \bibinfo {author} {\bibfnamefont {R.~E.}\ \bibnamefont {George}}, \bibinfo {author} {\bibfnamefont {H.}~\bibnamefont {Riemann}}, \bibinfo {author} {\bibfnamefont {N.~V.}\ \bibnamefont {Abrosimov}}, \bibinfo {author} {\bibfnamefont {P.}~\bibnamefont {Becker}}, \bibinfo {author} {\bibfnamefont {H.-J.}\ \bibnamefont {Pohl}}, \bibinfo {author} {\bibfnamefont {M.~L.~W.}\ \bibnamefont {Thewalt}}, \bibinfo {author} {\bibfnamefont {S.~A.}\ \bibnamefont {Lyon}},\ and\ \bibinfo {author} {\bibfnamefont {J.~J.~L.}\ \bibnamefont {Morton}},\ }\href {https://doi.org/10.1038/nnano.2013.117} {\bibfield  {journal} {\bibinfo  {journal} {Nature Nanotechnology}\ }\textbf {\bibinfo {volume} {8}},\ \bibinfo {pages} {561} (\bibinfo {year} {2013})}\BibitemShut {NoStop}%
\bibitem [{\citenamefont {Perkins}\ \emph {et~al.}(2026)\citenamefont {Perkins}, \citenamefont {Jorissen}, \citenamefont {Covaci},\ and\ \citenamefont {Ferreira}}]{long_paper}%
  \BibitemOpen
  \bibfield  {author} {\bibinfo {author} {\bibfnamefont {V.~I.}\ \bibnamefont {Perkins}, \bibfnamefont {David T.~S.}}, \bibinfo {author} {\bibfnamefont {B.}~\bibnamefont {Jorissen}}, \bibinfo {author} {\bibfnamefont {L.}~\bibnamefont {Covaci}},\ and\ \bibinfo {author} {\bibfnamefont {A.}~\bibnamefont {Ferreira}},\ }\href@noop {} {\bibinfo {title} {Theory of the electronic structure of proximitized bilayer graphene quantum dots: Continuum and atomistic approaches}} (\bibinfo {year} {2026})\BibitemShut {NoStop}%
\bibitem [{\citenamefont {Gmitra}\ and\ \citenamefont {Fabian}(2017)}]{Gmitra17}%
  \BibitemOpen
  \bibfield  {author} {\bibinfo {author} {\bibfnamefont {M.}~\bibnamefont {Gmitra}}\ and\ \bibinfo {author} {\bibfnamefont {J.}~\bibnamefont {Fabian}},\ }\href {https://doi.org/10.1103/PhysRevLett.119.146401} {\bibfield  {journal} {\bibinfo  {journal} {Phys. Rev. Lett.}\ }\textbf {\bibinfo {volume} {119}},\ \bibinfo {pages} {146401} (\bibinfo {year} {2017})}\BibitemShut {NoStop}%
\bibitem [{\citenamefont {Island}\ \emph {et~al.}(2019)\citenamefont {Island}, \citenamefont {Cui}, \citenamefont {Lewandowski}, \citenamefont {Khoo}, \citenamefont {Spanton}, \citenamefont {Zhou}, \citenamefont {Rhodes}, \citenamefont {Hone}, \citenamefont {Taniguchi}, \citenamefont {Watanabe}, \citenamefont {Levitov}, \citenamefont {Zaletel},\ and\ \citenamefont {Young}}]{Island19}%
  \BibitemOpen
  \bibfield  {author} {\bibinfo {author} {\bibfnamefont {J.~O.}\ \bibnamefont {Island}}, \bibinfo {author} {\bibfnamefont {X.}~\bibnamefont {Cui}}, \bibinfo {author} {\bibfnamefont {C.}~\bibnamefont {Lewandowski}}, \bibinfo {author} {\bibfnamefont {J.~Y.}\ \bibnamefont {Khoo}}, \bibinfo {author} {\bibfnamefont {E.~M.}\ \bibnamefont {Spanton}}, \bibinfo {author} {\bibfnamefont {H.}~\bibnamefont {Zhou}}, \bibinfo {author} {\bibfnamefont {D.}~\bibnamefont {Rhodes}}, \bibinfo {author} {\bibfnamefont {J.~C.}\ \bibnamefont {Hone}}, \bibinfo {author} {\bibfnamefont {T.}~\bibnamefont {Taniguchi}}, \bibinfo {author} {\bibfnamefont {K.}~\bibnamefont {Watanabe}}, \bibinfo {author} {\bibfnamefont {L.~S.}\ \bibnamefont {Levitov}}, \bibinfo {author} {\bibfnamefont {M.~P.}\ \bibnamefont {Zaletel}},\ and\ \bibinfo {author} {\bibfnamefont {A.~F.}\ \bibnamefont {Young}},\ }\href {https://doi.org/10.1038/s41586-019-1304-2} {\bibfield  {journal} {\bibinfo  {journal} {Nature}\ }\textbf {\bibinfo {volume} {571}},\ \bibinfo {pages}
  {85} (\bibinfo {year} {2019})}\BibitemShut {NoStop}%
\bibitem [{\citenamefont {Sierra}\ \emph {et~al.}(2021)\citenamefont {Sierra}, \citenamefont {Fabian}, \citenamefont {Kawakami}, \citenamefont {Roche},\ and\ \citenamefont {Valenzuela}}]{Sierra21}%
  \BibitemOpen
  \bibfield  {author} {\bibinfo {author} {\bibfnamefont {J.~F.}\ \bibnamefont {Sierra}}, \bibinfo {author} {\bibfnamefont {J.}~\bibnamefont {Fabian}}, \bibinfo {author} {\bibfnamefont {R.~K.}\ \bibnamefont {Kawakami}}, \bibinfo {author} {\bibfnamefont {S.}~\bibnamefont {Roche}},\ and\ \bibinfo {author} {\bibfnamefont {S.~O.}\ \bibnamefont {Valenzuela}},\ }\href {https://doi.org/10.1038/s41565-021-00936-x} {\bibfield  {journal} {\bibinfo  {journal} {Nature Nanotechnology}\ }\textbf {\bibinfo {volume} {16}},\ \bibinfo {pages} {856} (\bibinfo {year} {2021})}\BibitemShut {NoStop}%
\bibitem [{\citenamefont {Perkins}\ and\ \citenamefont {Ferreira}(2024)}]{Perkins2024_review}%
  \BibitemOpen
  \bibfield  {author} {\bibinfo {author} {\bibfnamefont {D.}~\bibnamefont {Perkins}}\ and\ \bibinfo {author} {\bibfnamefont {A.}~\bibnamefont {Ferreira}},\ }in\ \href {https://doi.org/https://doi.org/10.1016/B978-0-323-90800-9.00203-1} {\emph {\bibinfo {booktitle} {Encyclopedia of Condensed Matter Physics (Second Edition)}}},\ \bibinfo {editor} {edited by\ \bibinfo {editor} {\bibfnamefont {T.}~\bibnamefont {Chakraborty}}}\ (\bibinfo  {publisher} {Academic Press},\ \bibinfo {address} {Oxford},\ \bibinfo {year} {2024})\ \bibinfo {edition} {second edition}\ ed.,\ pp.\ \bibinfo {pages} {205--222}\BibitemShut {NoStop}%
\bibitem [{\citenamefont {Li}\ and\ \citenamefont {Koshino}(2019)}]{Yang_2019}%
  \BibitemOpen
  \bibfield  {author} {\bibinfo {author} {\bibfnamefont {Y.}~\bibnamefont {Li}}\ and\ \bibinfo {author} {\bibfnamefont {M.}~\bibnamefont {Koshino}},\ }\href {https://doi.org/10.1103/PhysRevB.99.075438} {\bibfield  {journal} {\bibinfo  {journal} {Phys. Rev. B}\ }\textbf {\bibinfo {volume} {99}},\ \bibinfo {pages} {075438} (\bibinfo {year} {2019})}\BibitemShut {NoStop}%
\bibitem [{\citenamefont {David}\ \emph {et~al.}(2019)\citenamefont {David}, \citenamefont {Rakyta}, \citenamefont {Korm{\'a}nyos},\ and\ \citenamefont {Burkard}}]{Alessandro_19}%
  \BibitemOpen
  \bibfield  {author} {\bibinfo {author} {\bibfnamefont {A.}~\bibnamefont {David}}, \bibinfo {author} {\bibfnamefont {P.}~\bibnamefont {Rakyta}}, \bibinfo {author} {\bibfnamefont {A.}~\bibnamefont {Korm{\'a}nyos}},\ and\ \bibinfo {author} {\bibfnamefont {G.}~\bibnamefont {Burkard}},\ }\href {https://doi.org/10.1103/PhysRevB.100.085412} {\bibfield  {journal} {\bibinfo  {journal} {Phys. Rev. B}\ }\textbf {\bibinfo {volume} {100}},\ \bibinfo {pages} {085412} (\bibinfo {year} {2019})}\BibitemShut {NoStop}%
\bibitem [{\citenamefont {Naimer}\ \emph {et~al.}(2021)\citenamefont {Naimer}, \citenamefont {Zollner}, \citenamefont {Gmitra},\ and\ \citenamefont {Fabian}}]{Naimer_21}%
  \BibitemOpen
  \bibfield  {author} {\bibinfo {author} {\bibfnamefont {T.}~\bibnamefont {Naimer}}, \bibinfo {author} {\bibfnamefont {K.}~\bibnamefont {Zollner}}, \bibinfo {author} {\bibfnamefont {M.}~\bibnamefont {Gmitra}},\ and\ \bibinfo {author} {\bibfnamefont {J.}~\bibnamefont {Fabian}},\ }\href {https://doi.org/10.1103/PhysRevB.104.195156} {\bibfield  {journal} {\bibinfo  {journal} {Phys. Rev. B}\ }\textbf {\bibinfo {volume} {104}},\ \bibinfo {pages} {195156} (\bibinfo {year} {2021})}\BibitemShut {NoStop}%
\bibitem [{\citenamefont {F{\"u}l{\"o}p}\ \emph {et~al.}(2021)\citenamefont {F{\"u}l{\"o}p}, \citenamefont {M{\'a}rffy}, \citenamefont {Zihlmann}, \citenamefont {Gmitra}, \citenamefont {T{\'o}v{\'a}ri}, \citenamefont {Szentp{\'e}teri}, \citenamefont {Kedves}, \citenamefont {Watanabe}, \citenamefont {Taniguchi}, \citenamefont {Fabian}, \citenamefont {Sch{\"o}nenberger}, \citenamefont {Makk},\ and\ \citenamefont {Csonka}}]{Fulop_2021}%
  \BibitemOpen
  \bibfield  {author} {\bibinfo {author} {\bibfnamefont {B.}~\bibnamefont {F{\"u}l{\"o}p}}, \bibinfo {author} {\bibfnamefont {A.}~\bibnamefont {M{\'a}rffy}}, \bibinfo {author} {\bibfnamefont {S.}~\bibnamefont {Zihlmann}}, \bibinfo {author} {\bibfnamefont {M.}~\bibnamefont {Gmitra}}, \bibinfo {author} {\bibfnamefont {E.}~\bibnamefont {T{\'o}v{\'a}ri}}, \bibinfo {author} {\bibfnamefont {B.}~\bibnamefont {Szentp{\'e}teri}}, \bibinfo {author} {\bibfnamefont {M.}~\bibnamefont {Kedves}}, \bibinfo {author} {\bibfnamefont {K.}~\bibnamefont {Watanabe}}, \bibinfo {author} {\bibfnamefont {T.}~\bibnamefont {Taniguchi}}, \bibinfo {author} {\bibfnamefont {J.}~\bibnamefont {Fabian}}, \bibinfo {author} {\bibfnamefont {C.}~\bibnamefont {Sch{\"o}nenberger}}, \bibinfo {author} {\bibfnamefont {P.}~\bibnamefont {Makk}},\ and\ \bibinfo {author} {\bibfnamefont {S.}~\bibnamefont {Csonka}},\ }\href {https://doi.org/10.1038/s41699-021-00262-9} {\bibfield  {journal} {\bibinfo  {journal} {npj 2D Materials and Applications}\ }\textbf
  {\bibinfo {volume} {5}},\ \bibinfo {pages} {82} (\bibinfo {year} {2021})}\BibitemShut {NoStop}%
\bibitem [{\citenamefont {Rockinger}\ \emph {et~al.}(2026)\citenamefont {Rockinger}, \citenamefont {Szentp{\'e}teri}, \citenamefont {Csonka}, \citenamefont {Marocko}, \citenamefont {Amann}, \citenamefont {Gan}, \citenamefont {George}, \citenamefont {Turchanin}, \citenamefont {Watanabe}, \citenamefont {Taniguchi}, \citenamefont {Weiss}, \citenamefont {Makk},\ and\ \citenamefont {Eroms}}]{Rockinger_26}%
  \BibitemOpen
  \bibfield  {author} {\bibinfo {author} {\bibfnamefont {T.}~\bibnamefont {Rockinger}}, \bibinfo {author} {\bibfnamefont {B.}~\bibnamefont {Szentp{\'e}teri}}, \bibinfo {author} {\bibfnamefont {S.}~\bibnamefont {Csonka}}, \bibinfo {author} {\bibfnamefont {M.}~\bibnamefont {Marocko}}, \bibinfo {author} {\bibfnamefont {J.}~\bibnamefont {Amann}}, \bibinfo {author} {\bibfnamefont {Z.}~\bibnamefont {Gan}}, \bibinfo {author} {\bibfnamefont {A.}~\bibnamefont {George}}, \bibinfo {author} {\bibfnamefont {A.}~\bibnamefont {Turchanin}}, \bibinfo {author} {\bibfnamefont {K.}~\bibnamefont {Watanabe}}, \bibinfo {author} {\bibfnamefont {T.}~\bibnamefont {Taniguchi}}, \bibinfo {author} {\bibfnamefont {D.}~\bibnamefont {Weiss}}, \bibinfo {author} {\bibfnamefont {P.}~\bibnamefont {Makk}},\ and\ \bibinfo {author} {\bibfnamefont {J.}~\bibnamefont {Eroms}},\ }\href {https://doi.org/10.1103/l413-8w3d} {\bibfield  {journal} {\bibinfo  {journal} {Phys. Rev. B}\ }\textbf {\bibinfo {volume} {113}},\ \bibinfo {pages} {245414} (\bibinfo
  {year} {2026})}\BibitemShut {NoStop}%
\bibitem [{\citenamefont {Wang}\ \emph {et~al.}(2019)\citenamefont {Wang}, \citenamefont {Che}, \citenamefont {Cao}, \citenamefont {Lyu}, \citenamefont {Watanabe}, \citenamefont {Taniguchi}, \citenamefont {Lau},\ and\ \citenamefont {Bockrath}}]{Wang_19}%
  \BibitemOpen
  \bibfield  {author} {\bibinfo {author} {\bibfnamefont {D.}~\bibnamefont {Wang}}, \bibinfo {author} {\bibfnamefont {S.}~\bibnamefont {Che}}, \bibinfo {author} {\bibfnamefont {G.}~\bibnamefont {Cao}}, \bibinfo {author} {\bibfnamefont {R.}~\bibnamefont {Lyu}}, \bibinfo {author} {\bibfnamefont {K.}~\bibnamefont {Watanabe}}, \bibinfo {author} {\bibfnamefont {T.}~\bibnamefont {Taniguchi}}, \bibinfo {author} {\bibfnamefont {C.~N.}\ \bibnamefont {Lau}},\ and\ \bibinfo {author} {\bibfnamefont {M.}~\bibnamefont {Bockrath}},\ }\href {https://doi.org/10.1021/acs.nanolett.9b02445} {\bibfield  {journal} {\bibinfo  {journal} {Nano Letters}\ }\textbf {\bibinfo {volume} {19}},\ \bibinfo {pages} {7028} (\bibinfo {year} {2019})}\BibitemShut {NoStop}%
\bibitem [{\citenamefont {Masseroni}\ \emph {et~al.}(2024)\citenamefont {Masseroni}, \citenamefont {Gull}, \citenamefont {Panigrahi}, \citenamefont {Jacobsen}, \citenamefont {Fischer}, \citenamefont {Tong}, \citenamefont {Gerber}, \citenamefont {Niese}, \citenamefont {Taniguchi}, \citenamefont {Watanabe}, \citenamefont {Levitov}, \citenamefont {Ihn}, \citenamefont {Ensslin},\ and\ \citenamefont {Duprez}}]{Masseroni_24}%
  \BibitemOpen
  \bibfield  {author} {\bibinfo {author} {\bibfnamefont {M.}~\bibnamefont {Masseroni}}, \bibinfo {author} {\bibfnamefont {M.}~\bibnamefont {Gull}}, \bibinfo {author} {\bibfnamefont {A.}~\bibnamefont {Panigrahi}}, \bibinfo {author} {\bibfnamefont {N.}~\bibnamefont {Jacobsen}}, \bibinfo {author} {\bibfnamefont {F.}~\bibnamefont {Fischer}}, \bibinfo {author} {\bibfnamefont {C.}~\bibnamefont {Tong}}, \bibinfo {author} {\bibfnamefont {J.~D.}\ \bibnamefont {Gerber}}, \bibinfo {author} {\bibfnamefont {M.}~\bibnamefont {Niese}}, \bibinfo {author} {\bibfnamefont {T.}~\bibnamefont {Taniguchi}}, \bibinfo {author} {\bibfnamefont {K.}~\bibnamefont {Watanabe}}, \bibinfo {author} {\bibfnamefont {L.}~\bibnamefont {Levitov}}, \bibinfo {author} {\bibfnamefont {T.}~\bibnamefont {Ihn}}, \bibinfo {author} {\bibfnamefont {K.}~\bibnamefont {Ensslin}},\ and\ \bibinfo {author} {\bibfnamefont {H.}~\bibnamefont {Duprez}},\ }\href {https://doi.org/10.1038/s41467-024-53324-z} {\bibfield  {journal} {\bibinfo  {journal} {Nature
  Communications}\ }\textbf {\bibinfo {volume} {15}},\ \bibinfo {pages} {9251} (\bibinfo {year} {2024})}\BibitemShut {NoStop}%
\bibitem [{\citenamefont {Perkins}\ \emph {et~al.}(2024)\citenamefont {Perkins}, \citenamefont {Veneri},\ and\ \citenamefont {Ferreira}}]{Perkins2024b}%
  \BibitemOpen
  \bibfield  {author} {\bibinfo {author} {\bibfnamefont {D.~T.~S.}\ \bibnamefont {Perkins}}, \bibinfo {author} {\bibfnamefont {A.}~\bibnamefont {Veneri}},\ and\ \bibinfo {author} {\bibfnamefont {A.}~\bibnamefont {Ferreira}},\ }\href {https://doi.org/10.1103/PhysRevB.109.L241404} {\bibfield  {journal} {\bibinfo  {journal} {Phys. Rev. B}\ }\textbf {\bibinfo {volume} {109}},\ \bibinfo {pages} {L241404} (\bibinfo {year} {2024})}\BibitemShut {NoStop}%
\bibitem [{\citenamefont {Sichau}\ \emph {et~al.}(2019)\citenamefont {Sichau}, \citenamefont {Prada}, \citenamefont {Anlauf}, \citenamefont {Lyon}, \citenamefont {Bosnjak}, \citenamefont {Tiemann},\ and\ \citenamefont {Blick}}]{Sichau_19}%
  \BibitemOpen
  \bibfield  {author} {\bibinfo {author} {\bibfnamefont {J.}~\bibnamefont {Sichau}}, \bibinfo {author} {\bibfnamefont {M.}~\bibnamefont {Prada}}, \bibinfo {author} {\bibfnamefont {T.}~\bibnamefont {Anlauf}}, \bibinfo {author} {\bibfnamefont {T.~J.}\ \bibnamefont {Lyon}}, \bibinfo {author} {\bibfnamefont {B.}~\bibnamefont {Bosnjak}}, \bibinfo {author} {\bibfnamefont {L.}~\bibnamefont {Tiemann}},\ and\ \bibinfo {author} {\bibfnamefont {R.~H.}\ \bibnamefont {Blick}},\ }\href {https://doi.org/10.1103/PhysRevLett.122.046403} {\bibfield  {journal} {\bibinfo  {journal} {Phys. Rev. Lett.}\ }\textbf {\bibinfo {volume} {122}},\ \bibinfo {pages} {046403} (\bibinfo {year} {2019})}\BibitemShut {NoStop}%
\bibitem [{\citenamefont {Sun}\ and\ \citenamefont {et~al.}(2023)}]{Sun2023}%
  \BibitemOpen
  \bibfield  {author} {\bibinfo {author} {\bibfnamefont {L.}~\bibnamefont {Sun}}\ and\ \bibinfo {author} {\bibnamefont {et~al.}},\ }\href {https://doi.org/10.1038/s41467-023-39453-x} {\bibfield  {journal} {\bibinfo  {journal} {Nature Communications}\ }\textbf {\bibinfo {volume} {14}},\ \bibinfo {pages} {3771} (\bibinfo {year} {2023})}\BibitemShut {NoStop}%
\bibitem [{\citenamefont {Rao}\ and\ \citenamefont {et~al.}(2023)}]{Rao2023}%
  \BibitemOpen
  \bibfield  {author} {\bibinfo {author} {\bibfnamefont {Q.}~\bibnamefont {Rao}}\ and\ \bibinfo {author} {\bibnamefont {et~al.}},\ }\href {https://doi.org/10.1038/s41467-023-41826-1} {\bibfield  {journal} {\bibinfo  {journal} {Nature Communications}\ }\textbf {\bibinfo {volume} {14}},\ \bibinfo {pages} {6124} (\bibinfo {year} {2023})}\BibitemShut {NoStop}%
\bibitem [{\citenamefont {Giovannetti}\ \emph {et~al.}(2007)\citenamefont {Giovannetti}, \citenamefont {Khomyakov}, \citenamefont {Brocks}, \citenamefont {Kelly},\ and\ \citenamefont {van~den Brink}}]{Giovannetti_2007}%
  \BibitemOpen
  \bibfield  {author} {\bibinfo {author} {\bibfnamefont {G.}~\bibnamefont {Giovannetti}}, \bibinfo {author} {\bibfnamefont {P.~A.}\ \bibnamefont {Khomyakov}}, \bibinfo {author} {\bibfnamefont {G.}~\bibnamefont {Brocks}}, \bibinfo {author} {\bibfnamefont {P.~J.}\ \bibnamefont {Kelly}},\ and\ \bibinfo {author} {\bibfnamefont {J.}~\bibnamefont {van~den Brink}},\ }\href {https://doi.org/10.1103/PhysRevB.76.073103} {\bibfield  {journal} {\bibinfo  {journal} {Phys. Rev. B}\ }\textbf {\bibinfo {volume} {76}},\ \bibinfo {pages} {073103} (\bibinfo {year} {2007})}\BibitemShut {NoStop}%
\bibitem [{\citenamefont {Ortix}\ \emph {et~al.}(2012)\citenamefont {Ortix}, \citenamefont {Yang},\ and\ \citenamefont {van~den Brink}}]{Ortix12}%
  \BibitemOpen
  \bibfield  {author} {\bibinfo {author} {\bibfnamefont {C.}~\bibnamefont {Ortix}}, \bibinfo {author} {\bibfnamefont {L.}~\bibnamefont {Yang}},\ and\ \bibinfo {author} {\bibfnamefont {J.}~\bibnamefont {van~den Brink}},\ }\href {https://doi.org/10.1103/PhysRevB.86.081405} {\bibfield  {journal} {\bibinfo  {journal} {Phys. Rev. B}\ }\textbf {\bibinfo {volume} {86}},\ \bibinfo {pages} {081405} (\bibinfo {year} {2012})}\BibitemShut {NoStop}%
\bibitem [{\citenamefont {Wallbank}\ \emph {et~al.}(2013)\citenamefont {Wallbank}, \citenamefont {Patel}, \citenamefont {Mucha-Kruczy\ifmmode~\acute{n}\else \'{n}\fi{}ski}, \citenamefont {Geim},\ and\ \citenamefont {Fal'ko}}]{Wallbank13}%
  \BibitemOpen
  \bibfield  {author} {\bibinfo {author} {\bibfnamefont {J.~R.}\ \bibnamefont {Wallbank}}, \bibinfo {author} {\bibfnamefont {A.~A.}\ \bibnamefont {Patel}}, \bibinfo {author} {\bibfnamefont {M.}~\bibnamefont {Mucha-Kruczy\ifmmode~\acute{n}\else \'{n}\fi{}ski}}, \bibinfo {author} {\bibfnamefont {A.~K.}\ \bibnamefont {Geim}},\ and\ \bibinfo {author} {\bibfnamefont {V.~I.}\ \bibnamefont {Fal'ko}},\ }\href {https://doi.org/10.1103/PhysRevB.87.245408} {\bibfield  {journal} {\bibinfo  {journal} {Phys. Rev. B}\ }\textbf {\bibinfo {volume} {87}},\ \bibinfo {pages} {245408} (\bibinfo {year} {2013})}\BibitemShut {NoStop}%
\bibitem [{\citenamefont {Jung}\ \emph {et~al.}(2015)\citenamefont {Jung}, \citenamefont {DaSilva}, \citenamefont {MacDonald},\ and\ \citenamefont {Adam}}]{Jung_2015}%
  \BibitemOpen
  \bibfield  {author} {\bibinfo {author} {\bibfnamefont {J.}~\bibnamefont {Jung}}, \bibinfo {author} {\bibfnamefont {A.~M.}\ \bibnamefont {DaSilva}}, \bibinfo {author} {\bibfnamefont {A.~H.}\ \bibnamefont {MacDonald}},\ and\ \bibinfo {author} {\bibfnamefont {S.}~\bibnamefont {Adam}},\ }\href {https://doi.org/10.1038/ncomms7308} {\bibfield  {journal} {\bibinfo  {journal} {Nature Communications}\ }\textbf {\bibinfo {volume} {6}},\ \bibinfo {pages} {6308} (\bibinfo {year} {2015})}\BibitemShut {NoStop}%
\bibitem [{\citenamefont {Zollner}\ \emph {et~al.}(2019)\citenamefont {Zollner}, \citenamefont {Gmitra},\ and\ \citenamefont {Fabian}}]{Zollner_2019}%
  \BibitemOpen
  \bibfield  {author} {\bibinfo {author} {\bibfnamefont {K.}~\bibnamefont {Zollner}}, \bibinfo {author} {\bibfnamefont {M.}~\bibnamefont {Gmitra}},\ and\ \bibinfo {author} {\bibfnamefont {J.}~\bibnamefont {Fabian}},\ }\href {https://doi.org/10.1103/PhysRevB.99.125151} {\bibfield  {journal} {\bibinfo  {journal} {Phys. Rev. B}\ }\textbf {\bibinfo {volume} {99}},\ \bibinfo {pages} {125151} (\bibinfo {year} {2019})}\BibitemShut {NoStop}%
\bibitem [{\citenamefont {Klein}\ \emph {et~al.}(2026)\citenamefont {Klein}, \citenamefont {Zondiner}, \citenamefont {Keren}, \citenamefont {Birkbeck}, \citenamefont {Inbar}, \citenamefont {Xiao}, \citenamefont {Zamir}, \citenamefont {Sidorova}, \citenamefont {Al~Ezzi}, \citenamefont {Peng}, \citenamefont {Watanabe}, \citenamefont {Taniguchi}, \citenamefont {Adam},\ and\ \citenamefont {Ilani}}]{Klein_2026}%
  \BibitemOpen
  \bibfield  {author} {\bibinfo {author} {\bibfnamefont {D.~R.}\ \bibnamefont {Klein}}, \bibinfo {author} {\bibfnamefont {U.}~\bibnamefont {Zondiner}}, \bibinfo {author} {\bibfnamefont {A.}~\bibnamefont {Keren}}, \bibinfo {author} {\bibfnamefont {J.}~\bibnamefont {Birkbeck}}, \bibinfo {author} {\bibfnamefont {A.}~\bibnamefont {Inbar}}, \bibinfo {author} {\bibfnamefont {J.}~\bibnamefont {Xiao}}, \bibinfo {author} {\bibfnamefont {Y.}~\bibnamefont {Zamir}}, \bibinfo {author} {\bibfnamefont {M.}~\bibnamefont {Sidorova}}, \bibinfo {author} {\bibfnamefont {M.~M.}\ \bibnamefont {Al~Ezzi}}, \bibinfo {author} {\bibfnamefont {L.}~\bibnamefont {Peng}}, \bibinfo {author} {\bibfnamefont {K.}~\bibnamefont {Watanabe}}, \bibinfo {author} {\bibfnamefont {T.}~\bibnamefont {Taniguchi}}, \bibinfo {author} {\bibfnamefont {S.}~\bibnamefont {Adam}},\ and\ \bibinfo {author} {\bibfnamefont {S.}~\bibnamefont {Ilani}},\ }\href {https://doi.org/10.1038/s41586-025-10085-z} {\bibfield  {journal} {\bibinfo  {journal} {Nature}\ }\textbf
  {\bibinfo {volume} {650}},\ \bibinfo {pages} {875} (\bibinfo {year} {2026})}\BibitemShut {NoStop}%
\bibitem [{SMr()}]{SMref}%
  \BibitemOpen
  \href@noop {} {}\bibinfo {note} {See the Supplemental Material, where we present the full tight-binding Hamiltonian and the details of the confinement potential. We also provide further studies regarding the effects of QD geometry, sign choices of the confinement potential and interlayer potential, interlayer skew hoppings, smoothness of the confinement potentials, and effective mass term induced by a substrate. We further derive the qubit selection rules for the circular QD, and provide the details of $T_1$ calulations in tight-binding models of BLG QD systems. The Supplemental Material includes Ref. \cite{Kuzmenko_2009} as an additional reference.}\BibitemShut {Stop}%
\bibitem [{\citenamefont {Knothe}\ and\ \citenamefont {Fal'ko}(2018)}]{Knothe_18}%
  \BibitemOpen
  \bibfield  {author} {\bibinfo {author} {\bibfnamefont {A.}~\bibnamefont {Knothe}}\ and\ \bibinfo {author} {\bibfnamefont {V.}~\bibnamefont {Fal'ko}},\ }\href {https://doi.org/10.1103/PhysRevB.98.155435} {\bibfield  {journal} {\bibinfo  {journal} {Phys. Rev. B}\ }\textbf {\bibinfo {volume} {98}},\ \bibinfo {pages} {155435} (\bibinfo {year} {2018})}\BibitemShut {NoStop}%
\bibitem [{\citenamefont {Lee}\ \emph {et~al.}(2020)\citenamefont {Lee}, \citenamefont {Knothe}, \citenamefont {Overweg}, \citenamefont {Eich}, \citenamefont {Gold}, \citenamefont {Kurzmann}, \citenamefont {Klasovika}, \citenamefont {Taniguchi}, \citenamefont {Wantanabe}, \citenamefont {Fal'ko}, \citenamefont {Ihn}, \citenamefont {Ensslin},\ and\ \citenamefont {Rickhaus}}]{Lee_20}%
  \BibitemOpen
  \bibfield  {author} {\bibinfo {author} {\bibfnamefont {Y.}~\bibnamefont {Lee}}, \bibinfo {author} {\bibfnamefont {A.}~\bibnamefont {Knothe}}, \bibinfo {author} {\bibfnamefont {H.}~\bibnamefont {Overweg}}, \bibinfo {author} {\bibfnamefont {M.}~\bibnamefont {Eich}}, \bibinfo {author} {\bibfnamefont {C.}~\bibnamefont {Gold}}, \bibinfo {author} {\bibfnamefont {A.}~\bibnamefont {Kurzmann}}, \bibinfo {author} {\bibfnamefont {V.}~\bibnamefont {Klasovika}}, \bibinfo {author} {\bibfnamefont {T.}~\bibnamefont {Taniguchi}}, \bibinfo {author} {\bibfnamefont {K.}~\bibnamefont {Wantanabe}}, \bibinfo {author} {\bibfnamefont {V.}~\bibnamefont {Fal'ko}}, \bibinfo {author} {\bibfnamefont {T.}~\bibnamefont {Ihn}}, \bibinfo {author} {\bibfnamefont {K.}~\bibnamefont {Ensslin}},\ and\ \bibinfo {author} {\bibfnamefont {P.}~\bibnamefont {Rickhaus}},\ }\href {https://doi.org/10.1103/PhysRevLett.124.126802} {\bibfield  {journal} {\bibinfo  {journal} {Phys. Rev. Lett.}\ }\textbf {\bibinfo {volume} {124}},\ \bibinfo {pages} {126802}
  (\bibinfo {year} {2020})}\BibitemShut {NoStop}%
\bibitem [{\citenamefont {Perkins}\ and\ \citenamefont {Betouras}(2026)}]{Perkins2026arxiv}%
  \BibitemOpen
  \bibfield  {author} {\bibinfo {author} {\bibfnamefont {D.~T.~S.}\ \bibnamefont {Perkins}}\ and\ \bibinfo {author} {\bibfnamefont {J.~J.}\ \bibnamefont {Betouras}},\ }\href@noop {} {\bibinfo {title} {{Pressure and Proximity Tuned Twisted Bilayer Graphene}}} (\bibinfo {year} {2026}),\ \bibinfo {note} {\href{https://doi.org/10.48550/arXiv.2605.06551}{arXiv:2609.20958 [cond-mat.mes-hall]}}\BibitemShut {NoStop}%
\bibitem [{twi()}]{twist_dependence}%
  \BibitemOpen
  \href@noop {} {}\bibinfo {note} {Following Refs. \cite{Perkins2024b,Bert2026}, we use a Fourier series to model the twist-angle dependence of SOC as follows: $\lambda_{sv}(\theta)=\sum_{n=0}^3\alpha_{n}\,\cos[3(1+2n)\theta]$, with $\alpha_0=-0.11$, $\alpha_1=0.055$, $\alpha_2=-0.0005$ and $\alpha_3=-0.012$ (in meV). This is representative of BLG/TMD system with a low proximity-induced SOC and allows us to capture the full $0^{\circ}$-$30^{\circ}$ range, while keeping $B^{*}$ under $1.5$ T}\BibitemShut {NoStop}%
\bibitem [{\citenamefont {Rashba}\ and\ \citenamefont {Sheka}(1991)}]{Rashba_1991ElectricDipole}%
  \BibitemOpen
  \bibfield  {author} {\bibinfo {author} {\bibfnamefont {E.~I.}\ \bibnamefont {Rashba}}\ and\ \bibinfo {author} {\bibfnamefont {V.~I.}\ \bibnamefont {Sheka}},\ }in\ \href@noop {} {\emph {\bibinfo {booktitle} {Landau Level Spectroscopy}}},\ \bibinfo {series} {Modern Problems in Condensed Matter Sciences}, Vol.\ \bibinfo {volume} {27.1},\ \bibinfo {editor} {edited by\ \bibinfo {editor} {\bibfnamefont {G.}~\bibnamefont {Landwehr}}\ and\ \bibinfo {editor} {\bibfnamefont {E.~I.}\ \bibnamefont {Rashba}}}\ (\bibinfo  {publisher} {North-Holland},\ \bibinfo {address} {Amsterdam},\ \bibinfo {year} {1991})\ pp.\ \bibinfo {pages} {131--206}\BibitemShut {NoStop}%
\bibitem [{\citenamefont {Golovach}\ \emph {et~al.}(2006)\citenamefont {Golovach}, \citenamefont {Borhani},\ and\ \citenamefont {Loss}}]{Golovach_2006}%
  \BibitemOpen
  \bibfield  {author} {\bibinfo {author} {\bibfnamefont {V.~N.}\ \bibnamefont {Golovach}}, \bibinfo {author} {\bibfnamefont {M.}~\bibnamefont {Borhani}},\ and\ \bibinfo {author} {\bibfnamefont {D.}~\bibnamefont {Loss}},\ }\href {https://doi.org/10.1103/PhysRevB.74.165319} {\bibfield  {journal} {\bibinfo  {journal} {Phys. Rev. B}\ }\textbf {\bibinfo {volume} {74}},\ \bibinfo {pages} {165319} (\bibinfo {year} {2006})}\BibitemShut {NoStop}%
\bibitem [{\citenamefont {Laird}\ \emph {et~al.}(2007)\citenamefont {Laird}, \citenamefont {Barthel}, \citenamefont {Rashba}, \citenamefont {Marcus}, \citenamefont {Hanson},\ and\ \citenamefont {Gossard}}]{Laird_2007}%
  \BibitemOpen
  \bibfield  {author} {\bibinfo {author} {\bibfnamefont {E.~A.}\ \bibnamefont {Laird}}, \bibinfo {author} {\bibfnamefont {C.}~\bibnamefont {Barthel}}, \bibinfo {author} {\bibfnamefont {E.~I.}\ \bibnamefont {Rashba}}, \bibinfo {author} {\bibfnamefont {C.~M.}\ \bibnamefont {Marcus}}, \bibinfo {author} {\bibfnamefont {M.~P.}\ \bibnamefont {Hanson}},\ and\ \bibinfo {author} {\bibfnamefont {A.~C.}\ \bibnamefont {Gossard}},\ }\href {https://doi.org/10.1103/PhysRevLett.99.246601} {\bibfield  {journal} {\bibinfo  {journal} {Phys. Rev. Lett.}\ }\textbf {\bibinfo {volume} {99}},\ \bibinfo {pages} {246601} (\bibinfo {year} {2007})}\BibitemShut {NoStop}%
\bibitem [{\citenamefont {Nowack}\ \emph {et~al.}(2007)\citenamefont {Nowack}, \citenamefont {Koppens}, \citenamefont {Nazarov},\ and\ \citenamefont {Vandersypen}}]{Nowack_2007}%
  \BibitemOpen
  \bibfield  {author} {\bibinfo {author} {\bibfnamefont {K.~C.}\ \bibnamefont {Nowack}}, \bibinfo {author} {\bibfnamefont {F.~H.~L.}\ \bibnamefont {Koppens}}, \bibinfo {author} {\bibfnamefont {Y.~V.}\ \bibnamefont {Nazarov}},\ and\ \bibinfo {author} {\bibfnamefont {L.~M.~K.}\ \bibnamefont {Vandersypen}},\ }\href {https://doi.org/10.1126/science.1148092} {\bibfield  {journal} {\bibinfo  {journal} {Science}\ }\textbf {\bibinfo {volume} {318}},\ \bibinfo {pages} {1430} (\bibinfo {year} {2007})}\BibitemShut {NoStop}%
\bibitem [{\citenamefont {Pioro-Ladri{\`e}re}\ \emph {et~al.}(2008)\citenamefont {Pioro-Ladri{\`e}re}, \citenamefont {Obata}, \citenamefont {Tokura}, \citenamefont {Shin}, \citenamefont {Kubo}, \citenamefont {Yoshida}, \citenamefont {Taniyama},\ and\ \citenamefont {Tarucha}}]{Ladriere_2008}%
  \BibitemOpen
  \bibfield  {author} {\bibinfo {author} {\bibfnamefont {M.}~\bibnamefont {Pioro-Ladri{\`e}re}}, \bibinfo {author} {\bibfnamefont {T.}~\bibnamefont {Obata}}, \bibinfo {author} {\bibfnamefont {Y.}~\bibnamefont {Tokura}}, \bibinfo {author} {\bibfnamefont {Y.~S.}\ \bibnamefont {Shin}}, \bibinfo {author} {\bibfnamefont {T.}~\bibnamefont {Kubo}}, \bibinfo {author} {\bibfnamefont {K.}~\bibnamefont {Yoshida}}, \bibinfo {author} {\bibfnamefont {T.}~\bibnamefont {Taniyama}},\ and\ \bibinfo {author} {\bibfnamefont {S.}~\bibnamefont {Tarucha}},\ }\href {https://doi.org/10.1038/nphys1053} {\bibfield  {journal} {\bibinfo  {journal} {Nature Physics}\ }\textbf {\bibinfo {volume} {4}},\ \bibinfo {pages} {776} (\bibinfo {year} {2008})}\BibitemShut {NoStop}%
\bibitem [{\citenamefont {Rashba}(2008)}]{Rashba_2008}%
  \BibitemOpen
  \bibfield  {author} {\bibinfo {author} {\bibfnamefont {E.~I.}\ \bibnamefont {Rashba}},\ }\href {https://doi.org/10.1103/PhysRevB.78.195302} {\bibfield  {journal} {\bibinfo  {journal} {Phys. Rev. B}\ }\textbf {\bibinfo {volume} {78}},\ \bibinfo {pages} {195302} (\bibinfo {year} {2008})}\BibitemShut {NoStop}%
\bibitem [{\citenamefont {Suzuura}\ and\ \citenamefont {Ando}(2002)}]{Suzuura_2002}%
  \BibitemOpen
  \bibfield  {author} {\bibinfo {author} {\bibfnamefont {H.}~\bibnamefont {Suzuura}}\ and\ \bibinfo {author} {\bibfnamefont {T.}~\bibnamefont {Ando}},\ }\href {https://doi.org/10.1103/PhysRevB.65.235412} {\bibfield  {journal} {\bibinfo  {journal} {Phys. Rev. B}\ }\textbf {\bibinfo {volume} {65}},\ \bibinfo {pages} {235412} (\bibinfo {year} {2002})}\BibitemShut {NoStop}%
\bibitem [{\citenamefont {Lazzeri}\ \emph {et~al.}(2008)\citenamefont {Lazzeri}, \citenamefont {Attaccalite}, \citenamefont {Wirtz},\ and\ \citenamefont {Mauri}}]{Lazzeri_2008}%
  \BibitemOpen
  \bibfield  {author} {\bibinfo {author} {\bibfnamefont {M.}~\bibnamefont {Lazzeri}}, \bibinfo {author} {\bibfnamefont {C.}~\bibnamefont {Attaccalite}}, \bibinfo {author} {\bibfnamefont {L.}~\bibnamefont {Wirtz}},\ and\ \bibinfo {author} {\bibfnamefont {F.}~\bibnamefont {Mauri}},\ }\href {https://doi.org/10.1103/PhysRevB.78.081406} {\bibfield  {journal} {\bibinfo  {journal} {Phys. Rev. B}\ }\textbf {\bibinfo {volume} {78}},\ \bibinfo {pages} {081406(R)} (\bibinfo {year} {2008})}\BibitemShut {NoStop}%
\bibitem [{\citenamefont {Banszerus}\ \emph {et~al.}(2025)\citenamefont {Banszerus}, \citenamefont {Hecker}, \citenamefont {Wang}, \citenamefont {M{\"o}ller}, \citenamefont {Watanabe}, \citenamefont {Taniguchi}, \citenamefont {Burkard}, \citenamefont {Volk},\ and\ \citenamefont {Stampfer}}]{Banszerus_2025}%
  \BibitemOpen
  \bibfield  {author} {\bibinfo {author} {\bibfnamefont {L.}~\bibnamefont {Banszerus}}, \bibinfo {author} {\bibfnamefont {K.}~\bibnamefont {Hecker}}, \bibinfo {author} {\bibfnamefont {L.}~\bibnamefont {Wang}}, \bibinfo {author} {\bibfnamefont {S.}~\bibnamefont {M{\"o}ller}}, \bibinfo {author} {\bibfnamefont {K.}~\bibnamefont {Watanabe}}, \bibinfo {author} {\bibfnamefont {T.}~\bibnamefont {Taniguchi}}, \bibinfo {author} {\bibfnamefont {G.}~\bibnamefont {Burkard}}, \bibinfo {author} {\bibfnamefont {C.}~\bibnamefont {Volk}},\ and\ \bibinfo {author} {\bibfnamefont {C.}~\bibnamefont {Stampfer}},\ }\href {https://doi.org/10.1103/dkgn-pfjb} {\bibfield  {journal} {\bibinfo  {journal} {Phys. Rev. B}\ }\textbf {\bibinfo {volume} {112}},\ \bibinfo {pages} {035409} (\bibinfo {year} {2025})}\BibitemShut {NoStop}%
\bibitem [{\citenamefont {Wang}\ and\ \citenamefont {Burkard}(2025)}]{Wang_2025}%
  \BibitemOpen
  \bibfield  {author} {\bibinfo {author} {\bibfnamefont {L.}~\bibnamefont {Wang}}\ and\ \bibinfo {author} {\bibfnamefont {G.}~\bibnamefont {Burkard}},\ }\href {https://doi.org/10.1103/j6cp-6m5j} {\bibfield  {journal} {\bibinfo  {journal} {Phys. Rev. Res.}\ }\textbf {\bibinfo {volume} {7}},\ \bibinfo {pages} {043061} (\bibinfo {year} {2025})}\BibitemShut {NoStop}%
\bibitem [{\citenamefont {Shevchenko}\ \emph {et~al.}(2010)\citenamefont {Shevchenko}, \citenamefont {Ashhab},\ and\ \citenamefont {Nori}}]{Shevchenko_2010}%
  \BibitemOpen
  \bibfield  {author} {\bibinfo {author} {\bibfnamefont {S.}~\bibnamefont {Shevchenko}}, \bibinfo {author} {\bibfnamefont {S.}~\bibnamefont {Ashhab}},\ and\ \bibinfo {author} {\bibfnamefont {F.}~\bibnamefont {Nori}},\ }\href {https://doi.org/https://doi.org/10.1016/j.physrep.2010.03.002} {\bibfield  {journal} {\bibinfo  {journal} {Physics Reports}\ }\textbf {\bibinfo {volume} {492}},\ \bibinfo {pages} {1} (\bibinfo {year} {2010})}\BibitemShut {NoStop}%
\bibitem [{\citenamefont {Rashba}\ and\ \citenamefont {Efros}(2003)}]{Rashba_2003}%
  \BibitemOpen
  \bibfield  {author} {\bibinfo {author} {\bibfnamefont {E.~I.}\ \bibnamefont {Rashba}}\ and\ \bibinfo {author} {\bibfnamefont {A.~L.}\ \bibnamefont {Efros}},\ }\href {https://doi.org/10.1103/PhysRevLett.91.126405} {\bibfield  {journal} {\bibinfo  {journal} {Phys. Rev. Lett.}\ }\textbf {\bibinfo {volume} {91}},\ \bibinfo {pages} {126405} (\bibinfo {year} {2003})}\BibitemShut {NoStop}%
\bibitem [{\citenamefont {Kuzmenko}\ \emph {et~al.}(2009)\citenamefont {Kuzmenko}, \citenamefont {Crassee}, \citenamefont {van~der Marel}, \citenamefont {Blake},\ and\ \citenamefont {Novoselov}}]{Kuzmenko_2009}%
  \BibitemOpen
  \bibfield  {author} {\bibinfo {author} {\bibfnamefont {A.~B.}\ \bibnamefont {Kuzmenko}}, \bibinfo {author} {\bibfnamefont {I.}~\bibnamefont {Crassee}}, \bibinfo {author} {\bibfnamefont {D.}~\bibnamefont {van~der Marel}}, \bibinfo {author} {\bibfnamefont {P.}~\bibnamefont {Blake}},\ and\ \bibinfo {author} {\bibfnamefont {K.~S.}\ \bibnamefont {Novoselov}},\ }\href {https://doi.org/10.1103/PhysRevB.80.165406} {\bibfield  {journal} {\bibinfo  {journal} {Phys. Rev. B}\ }\textbf {\bibinfo {volume} {80}},\ \bibinfo {pages} {165406} (\bibinfo {year} {2009})}\BibitemShut {NoStop}%
\bibitem [{\citenamefont {Jorissen}\ \emph {et~al.}(2026)\citenamefont {Jorissen}, \citenamefont {Partoens}, \citenamefont {Ferreira},\ and\ \citenamefont {Covaci}}]{Bert2026}%
  \BibitemOpen
  \bibfield  {author} {\bibinfo {author} {\bibfnamefont {B.}~\bibnamefont {Jorissen}}, \bibinfo {author} {\bibfnamefont {B.}~\bibnamefont {Partoens}}, \bibinfo {author} {\bibfnamefont {A.}~\bibnamefont {Ferreira}},\ and\ \bibinfo {author} {\bibfnamefont {L.}~\bibnamefont {Covaci}},\ }\href@noop {} {\bibinfo {title} {{Influence of Electrostatic Environment on the Proximity Spin-Orbit Coupling in Graphene on Transition-Metal Dichalcogenides}}} (\bibinfo {year} {2026}),\ \bibinfo {note} {\href{https://arxiv.org/abs/2609.25305} {arXiv:2609.25305 [cond-mat.mes-hall]}}\BibitemShut {NoStop}%
\bibitem [{SM_()}]{SM_note}%
  \BibitemOpen
  \href@noop {} {}\bibinfo {note} {We use the parameters as determined in an infrared spectroscopy experimental study of Ref. \cite{Kuzmenko_2009}: $\gamma_0 = 3.13$ eV, $\gamma_1 = 0.378$ eV, $\gamma_3 = 0.32$, $\gamma_4 = 0.11$ and $\Delta_{d} = 0.019$ eV.}\BibitemShut {Stop}%
\end{thebibliography}
\end{document}